\documentclass[12pt,letterpaper]{article}
\usepackage[utf8]{inputenc}
\usepackage{geometry}
\usepackage{setspace}
\setdisplayskipstretch{1} %
\usepackage{newtxtext,newtxmath} %
\usepackage{titlesec} %
\titleformat{\section}{\centering\normalsize\scshape}{\thesection.}{0.5em}{}
\titlespacing*{\section}{0pt}{12pt plus 2pt minus 2pt}{6pt}
\titlespacing*{\subsection}{0pt}{9pt plus 2pt minus 1pt}{4pt}
\titlespacing*{\subsubsection}{0pt}{6pt plus 1pt minus 1pt}{3pt}
\titleformat{\subsection}{\normalsize\itshape}{\thesubsection.}{0.5em}{}
\titleformat{\subsubsection}{\normalsize\itshape}{\thesubsubsection.}{0.5em}{}
\usepackage{amsmath}
\usepackage{mathtools}
\mathtoolsset{showonlyrefs}
\usepackage{caption}
\usepackage{enumerate}

\usepackage[hidelinks]{hyperref}
\usepackage[section]{placeins}

\usepackage{adjustbox}

\usepackage{tikz}
\usetikzlibrary{decorations.pathreplacing}
\usepackage{multicol}
\usepackage[round]{natbib} %
\setcitestyle{authoryear,open={(},close={)},citesep={,},aysep={,},yysep={,}}
\usepackage[ruled,vlined]{algorithm2e}

\usepackage{tcolorbox}
\usepackage{graphicx}
\usepackage{multirow}
\usepackage{tabularx}
\usepackage[english]{babel}
\usepackage{wrapfig}
\usepackage{float}

\usepackage{enumitem}

\definecolor{OliveGreen}{rgb}{0.23, 0.50, 0.22}

\usepackage[dvipsnames]{xcolor}

\usepackage{mdframed}
\newmdenv[]{kotak}
\usepackage{authblk}
\usepackage{booktabs}
\newcolumntype{Y}{>{\centering\arraybackslash}X}

\usepackage{fancyhdr}%
\usepackage{lastpage} 
\tcbuselibrary{theorems}
\makeatother
\newtcbtheorem[number within=section]{mytheo}{Theorem}%
{colback=white,colframe=black!35!black,fonttitle=\bfseries}{th}

\newcommand{\para}[1]{\left ( #1 \right )}

\DeclareMathOperator*{\argmax}{argmax}
\DeclareMathOperator*{\argmin}{argmin}

\usepackage{subcaption}
\usepackage{wasysym}

\usepackage{pgffor} %

\usepackage{bbm}
\usepackage{pdflscape}

\usepackage{threeparttable}
\usepackage{array}
\usepackage{makecell}

\usepackage{amsthm}

\newtheoremstyle{ecta}{6pt}{6pt}{\itshape}{}{\scshape}{:}{.5em}{}
\theoremstyle{ecta}

\newtheorem{theorem}{Theorem}

\newtheorem{lemma}{Lemma}

\newtheorem{assumption}{Assumption}

\newtheorem{corollary}{Corollary}

\usepackage{dsfont} %
\usepackage{amsfonts,bm,nicefrac,textcomp,ragged2e,afterpage}
\usepackage[figuresright]{rotating}
\usepackage{rccol}
\usetikzlibrary{positioning}
\newcolumntype{q}{R[.][.]{1}{4}}
\newcolumntype{Z}{>{\raggedright\arraybackslash}X}
\allowdisplaybreaks

\makeatletter
\def\blfootnote{\xdef\@thefnmark{}\@footnotetext}
\makeatother

\newcommand{\interior}[1]{{\kern0pt#1}^{\mathrm{o}}}

\theoremstyle{ecta}

\theoremstyle{definition}

\newcommand{\restatename}{}
\theoremstyle{ecta}

\input{importlabels}
\ImportLabels{S-}{supplement_labels.tex} %

\date{}

\begin{document}
\noeqref{Eq:A_rho1,eq:local_full_bound,eq:local_block_bound}

\begingroup
\renewcommand{\thefootnote}{\fnsymbol{footnote}}
\begin{center}
{\Large Breakpoint detection in state-space models}\\[10pt]
{\normalsize Kathrine By Larsen\footnote{Department of Economics and Business Economics, Aarhus University, Denmark. E-mail: \href{mailto:kblarsen@econ.au.dk}{kblarsen@econ.au.dk}. I thank Mikkel Bennedsen, Eric Hillebrand, Siem Jan Koopman, Bent Nielsen, and Luke Taylor for helpful discussions, feedback, and support. I am a member of the Center for Research in Energy: Economics and Markets (CoRE), Aarhus University, and acknowledge its support.}}
\end{center}
\endgroup
\setcounter{footnote}{0}
\vspace{2pt}
\begin{list}{}{\setlength{\leftmargin}{1.5em}\setlength{\rightmargin}{1.5em}}
\item[] We develop a maximum likelihood framework for estimating multiple breakpoints in linear Gaussian state-space models. Breakpoints and regime-specific parameters are estimated by maximizing the Kalman-filter log-likelihood over trimmed partitions. The breakpoint estimators are consistent, and the regime-specific parameter estimators have the same asymptotic distribution as if the breakpoints were known. Under shrinking-break magnitudes, the local likelihood converges to a two-sided Brownian motion with linear drift, which holds for latent as well as observed states and yields feasible confidence intervals. Under fixed-break magnitudes, the estimator recovers the classical regression-based limit when the state consists of observed lags and regressors. To select the number of breakpoints, we propose a modified Bayesian information criterion and state-space analogues of standard likelihood-ratio tests, and develop an iterative algorithm that avoids exhaustive partition search. The method is evaluated in Monte Carlo experiments and applied to a mixed-frequency dynamic factor model of U.S.\ economic activity.

\item[] \textsc{Keywords:} Structural change, breakpoints, state-space models, Kalman filter, maximum likelihood, dynamic factor models.

\item[] \textsc{JEL Classification:} C22, C32, C13.
\end{list}

\section{Introduction}
Structural change, or a breakpoint, refers to a discrete change in the parameters governing a time series process. Such changes can alter persistence, variance, and other dynamic features of the data, so ignoring them may lead to misleading inference and poor forecasts \citep{BaiPerrson1998, BaiPerron2003}. In economic applications, dating structural change is often of substantive interest, as estimated break dates can be linked to policy interventions, institutional reforms, crises, or regime shifts \citep{Hansen2001, CasiniPerron2019}.

In this paper, we propose a maximum likelihood approach for estimating multiple breakpoints in linear Gaussian state-space models with stable dynamics within each regime. This broadens the scope of breakpoint analysis to include autoregressive moving average (ARMA) processes, unobserved-components models, and dynamic factor models, as well as other specifications involving latent states, missing observations, or mixed-frequency data. Our contribution combines limiting distributions, feasible confidence intervals and tests for multiple breakpoints in a framework that allows latent states.

The existing breakpoint literature is largely formulated for regression-based models, including autoregressive specifications, in which parameters subject to structural change enter the conditional mean or variance directly. Early econometric contributions focused on testing for parameter instability at unknown break dates, while subsequent work developed methods for estimating multiple breaks in linear regression models \citep{Andrews1993, AndrewsLee1996, Bai1997, BaiPerrson1998, BaiPerron2003}. General-to-specific approaches use automatic variable selection to isolate breakpoints from a fully saturated model \citep[][among others]{Santos2008, HendryMizon2011, CastleDoornikHendry2012}, while specific-to-general approaches add breakpoints through sequential testing or model expansion. The partition-based method considered here estimates breakpoints by optimizing an objective function over admissible partitions. Recent contributions extend the analysis to persistent vector autoregressions \citep{AndersenVarneskov2022}, dynamic linear models \citep{HorvathLajosLiu2022}, interactive-effects panels \citep{KaraviasNarayanWesterlund2023}, and large-dimensional factor models \citep{BaiDuanHan2023, BaiDuanHan2024}, as well as the Phillips curve, panels with non-common breaks, and model uncertainty \citep{SmithTimmermann2025, Smith2024, ChibSmith2025}. For general time series models, \citet{Ling2007, Ling2016} and \citet{BardetKengneWintenberger2012} develop tests, limiting distributions, and multiple-break consistency for objectives that are additively separable across regimes, but they give no confidence intervals for multiple break dates and no tests for the number of breaks. The likelihood studied here is not separable, since the Kalman filter carries the filtered state across each candidate breakpoint.

A related literature models regime changes through stochastic switching mechanisms, allowing recurrent and probabilistic transitions between regimes \citep{Hamilton1989, Kimnelson1999}.  This contrasts with the breakpoint approach considered here, where regime changes occur at fixed, but unknown, dates and are interpreted as permanent breaks in the underlying data-generating process. Such a formulation is natural in settings where breakpoints reflect events that are not expected to reverse.

Linear Gaussian state-space models provide the general framework for our contribution, separating the dynamics of a latent state from the measurement process and allowing measurement error to be modeled explicitly \citep{durbin2012time, Harvey1989}. Related structural change work includes the score-based intervention diagnostics of \citet{AtkinsonKoopmanShephard1997} and the Bayesian samplers of \citet{GiordaniKohn2008} for breakpoint and mixture-innovation models. We instead study classical maximum likelihood estimation and asymptotic inference for multiple breakpoints. Extending the breakpoint theory of \citet{Bai2000} and \citet{QuPerron2007} to this setting is not immediate when the state is latent. Moving a candidate breakpoint changes not only the assignment of observations to regimes but also the filtered state and covariance inherited by subsequent observations. The likelihood is therefore not additively separable across regimes, and the effect of the filtering recursion across a candidate breakpoint must be controlled. This carried-state dependence is the main technical difficulty. We address it through global and local likelihood comparisons that establish consistency and, under shrinking breaks, feasible inference for break dates even when the state is latent.

We make three main contributions. First, we establish an asymptotic theory for breakpoint estimation and inference. We prove consistency of the estimated breakpoints and regime-specific parameter estimators, and derive the asymptotic distribution of the breakpoint estimators. Under shrinking-break magnitudes, the local likelihood converges to a two-sided process formed from independent Brownian motions with linear drift. We give consistent estimators of the scale quantities needed for feasible confidence intervals. Under fixed-break magnitudes, the breakpoint estimator recovers the classical argmax limit of \citet{Bai2000} and \citet{QuPerron2007} when the state consists of observed lags and regressors. The analysis combines standard likelihood theory for linear Gaussian state-space models \citep{HannanDeistler2012} with likelihood comparison arguments from the structural break literature \citep{BaiLumsdaineStock1998, Bai2000, QuPerron2007}. We develop the theory for a full-break model and extend it to partial-break specifications through cross-regime equality restrictions.

Second, we develop procedures for model selection, testing, and estimation. We introduce a modified Bayesian information criterion and establish its consistency, based on \citet{Yao1988}. We also develop state-space analogues of the sup-LR, double-maximum, and sequential likelihood-ratio tests of \citet{BaiPerrson1998,BaiPerron2003} and \citet{QuPerron2007}, and derive their asymptotic null distributions. For a given number of breaks, we propose an iterative algorithm that avoids exhaustive search.\footnote{An R implementation of the method, with the Kalman filter written in C++, is included in the replication package.}
We examine finite sample performance in mean-shift and piecewise ARMA(1,1) designs and, in the Supplement, in a mixed-frequency dynamic factor design. Without breakpoints, the modified BIC rarely selects spurious breakpoints. The double-maximum test and the sequential procedure can over-reject when many parameters are allowed to change. When the innovation variance changes across regimes, modeling this change in the likelihood can substantially improve breakpoint precision.

Third, we adapt the mixed-frequency dynamic factor model of \citet{mariano2003} to allow for breakpoints in the dynamics of the latent common factor. Applied to quarterly GDP and monthly indicators of aggregate economic activity, the model identifies breaks associated with the Great Moderation and the COVID-19 pandemic.

In Section~\ref{Model}, we introduce the model and estimation framework. In Section~\ref{Theory}, we present the asymptotic theory. In Sections~\ref{m_selection} and~\ref{Algo}, we discuss selection of the number of breakpoints and the estimation algorithm. In Sections~\ref{Simulation} and~\ref{Application}, we report the simulation results and the empirical application. We conclude in Section~\ref{Conclusion}.

\section{Model and estimation}
\label{Model}
Consider the linear Gaussian state-space model with \(m\) breakpoints in a time series with $T$ observations. Let the breakpoint parameters satisfy
\begin{align}
    0 &= k_0 < k_1 < \cdots < k_m < k_{m+1} = T,
\end{align}
and define regime \(j\) by the index set $\{k_{j-1}+1,\ldots,k_j\}$ for $j=1,\ldots,m+1$.
Within regime \(j\), the model takes the linear Gaussian state-space form {\citep{durbin2012time}},
\begin{equation}
\begin{aligned}
y_t &= Z^{(j)} \alpha_t + \varepsilon_t,  \quad& \varepsilon_t &\sim \mathcal{N}\left(0, H^{(j)}\right), \\
\alpha_{t+1} &= A^{(j)} \alpha_t + R^{(j)} \eta_t, \quad& \eta_t &\sim \mathcal{N}\left(0, Q^{(j)}\right),
\end{aligned}
\label{SS}
\end{equation}

where $y_t$ is the $(N\times 1)$ vector of observed variables, $\alpha_t$ the
$(q\times 1)$ state vector, and $\eta_t$ the $(q_\eta\times 1)$ state disturbance.
 In each regime \(j\), the system matrices  $Z^{(j)}\in\mathbb R^{N\times q}$, $A^{(j)}\in\mathbb R^{q\times q}$, 
$H^{(j)}\in\mathbb R^{N\times N}$,
$R^{(j)}\in\mathbb R^{q\times q_\eta}$, and $Q^{(j)}\in\mathbb R^{q_\eta\times q_\eta}$ are determined by a regime-specific parameter vector \(\gamma_j \in \Gamma \subset \mathbb R^p\).
The initial state satisfies \(\alpha_1 \sim \mathcal N(a_1,P_1)\), independent of \(\{\varepsilon_t\}\) and \(\{\eta_t\}\), with \(a_1\) and \(P_1\) given by the stationary distribution implied by \(\gamma_1\). Diffuse initialization is not covered by the framework developed here.
No continuity restriction is imposed at the breakpoints, so structural change is represented by discrete shifts in the regime-specific system matrices. The filtering recursion carries the state and its covariance across each breakpoint. The transition into period $t+1$ uses the system matrices of the regime that contains $t+1$, so regime $j$ governs $\alpha_t$ and $y_t$ for $t\in\{k_{j-1}+1,\ldots,k_j\}$.

The objective is to estimate the breakpoints and the regime-specific parameters from a sample \(\{y_t\}_{t=1}^T\). True values are denoted by a superscript \(0\). Let $\gamma^0 = (\gamma_1^0,\ldots,\gamma_{m+1}^0)$ and $k^0 = (k_1^0,\ldots,k_m^0)$
with the convention \(k_0^0=0\) and \(k_{m+1}^0=T\). The number of breakpoints may be unknown, with true value \(m^0\), but throughout the theoretical analysis \(m\) is treated as known and fixed. Selection of \(m\) is discussed in Section~\ref{m_selection}. Estimation is done by maximum likelihood using the Kalman filter {\citep{Kalman1960}}. 
Let $\mathcal F_t = \sigma(y_1,\ldots,y_t)$, with $\mathcal F_0$ being trivial. When observed regressors $x_t$ are present, we set
$\mathcal F_t = \sigma(y_1,x_1,\ldots,y_t,x_t)$. For a candidate partition \(k=(k_1,\ldots,k_m)\) and regime parameters \(\gamma=(\gamma_1,\ldots,\gamma_{m+1})\), let
$
f_t(y_t \mid \mathcal F_{t-1};k,\gamma)$
denote the one-step-ahead conditional density produced by the Kalman filter under the piecewise state-space specification associated with \((k,\gamma)\).  The sample likelihood for the model with $m$ breakpoints is given as
\begin{align}
    &L_T(k,\gamma)=\prod_{t=1}^T \,  f_t(y_t \mid \mathcal F_{t-1};k,\gamma),
\end{align}
and the corresponding log-likelihood is $\ell_T(k,\gamma)=\log L_T(k,\gamma)$.
Write the time $t$ log-likelihood contribution as
$
\ell_t\left(k,\gamma\right)
=
\log f_t\left(y_t \mid \mathcal F_{t-1};k,\gamma\right)$.
The conditions below are imposed one regime at
a time under a constant parameter, so neither the partition nor the regime
index enters. With a slight abuse of notation we then write $\ell_t(\gamma)$
for the contribution of the filter that uses this regime-wise parameter at every date, where $\gamma\in\Gamma$ denotes a
generic value of that regime-wise parameter vector rather than the stacked
vector $(\gamma_1,\ldots,\gamma_{m+1})$.

To ensure that each regime contains an asymptotically non-vanishing fraction of the sample, we impose a trimming condition as in \citet{BaiPerrson1998, BaiPerron2003, QuPerron2007}. Fix \(\rho \in (0,1)\) and define the admissible set of partitions by
\begin{align}
    \mathcal K_\rho  = &\left\{(k_1,\ldots,k_m)\in\{1,\ldots,T-1\}^m:  k_j-k_{j-1}\ge \lfloor \rho T\rfloor \ \text{for }j=1,\ldots,m+1 \right\}, \label{admissible_set}
\end{align}
where \(k_0=0\) and \(k_{m+1}=T\). This condition imposes a minimum regime length and allows candidate partitions that need not coincide with the true partition, including partitions that place candidate breaks inside a true regime.
For each candidate partition \(k \in \mathcal K_\rho\), define the regime parameter estimator
\begin{align}
\hat{\gamma}(k)&=\argmax_{\gamma\in\Gamma^{m+1}}\ell_T(k,\gamma), \nonumber
\intertext{where \(\Gamma^{m+1}\) denotes the \((m+1)\)-fold Cartesian product of \(\Gamma\). These estimated parameters are then substituted into the objective function, resulting in a profile log-likelihood associated with each set of breakpoints $\ell_T(k)=\ell_T\left(k,\hat{\gamma}(k)\right)$ and the breakpoint estimator is}
\hat{k}&=\left(\hat{k}_1,\ldots,\hat{k}_m\right) \in \argmax_{k\in \mathcal K_\rho} \, \ell_T(k). \nonumber
\end{align}
Given \(\hat{k}\), the corresponding regime parameter estimator is $  \hat{\gamma} = \hat{\gamma}\para{\hat k} = \para{\hat{\gamma}_1, \ldots, \hat{\gamma}_{m+1}}.$
This joint profile-likelihood formulation follows the partition-based approach of \citet{BaiLumsdaineStock1998, Bai2000, QuPerron2007}, adapted to the state-space setting. If the maximum is attained on more than one partition, the smallest
maximizing partition is selected, where partitions are ordered by
comparing their breakpoint locations from left to right.

Because the filtered state and its covariance are carried across each candidate breakpoint, likelihood contributions after a
candidate breakpoint depend partly on the filtering recursion before
that breakpoint. This dependence is absent when the state consists of observed lags and regressors, but it remains important for other states, including latent ones. Section~\ref{Theory} examines how this
distinction affects the asymptotic properties of the breakpoint estimator.

\section{Asymptotic theory}

In this section, the number of breakpoints, $m$, is assumed to be known. %

Throughout, $\|\cdot\|$ denotes the Euclidean norm for vectors and the spectral norm for matrices, and $|\cdot|$ denotes the absolute value for scalars. The convergence in probability and in distribution are denoted by $\xrightarrow{p}$ and $\overset{d}{\rightarrow}$, respectively. We write $O_p(1)$ for a sequence bounded in probability and $o_p(1)$ for a sequence converging in probability to zero. 

\label{Theory}
\subsection{Assumptions}
\label{sec:assumptions}

The assumptions combine standard state-space regularity conditions with conditions for identification and consistent breakpoint estimation. They are formulated for the true partition, and the key probabilistic conditions are imposed within each regime.

\begin{assumption}\label{A1_bai}
In Model \eqref{SS}, the following conditions hold.
\begin{enumerate}[label=(\roman*), ref=\theassumption(\roman*)]
\item\label{A1_bai:i}
The sequences $\{\varepsilon_t\}_{t=1}^{T}$ and $\{\eta_t\}_{t=1}^{T}$ are serially and mutually independent.
\item\label{A1_bai:ii}
For each regime $j=1,\ldots,m+1$, the matrices $H^{(j)}$ and $Q^{(j)}$ are symmetric and positive semi-definite.
\item\label{A1_bai:iii}
The initial state $\alpha_1$ is independent of $\{(\varepsilon_t,\eta_t)\}_{t\ge 1}$ and is distributed according to the stationary distribution implied by the regime parameter $\gamma_1^0$.
\end{enumerate}
\end{assumption}

\begin{assumption}\label{A3_bai}
For $i=1,\ldots,m$, $k_i^0 = \lfloor T \tau_i^0 \rfloor,$ with $0 < \tau_1^0 < \tau_2^0 < \cdots < \tau_m^0 < 1.$
Moreover, there exists $\rho_0>0$ such that $\min_{j=1,\ldots,m+1}(\tau_j^0-\tau_{j-1}^0)\ge \rho_0$ where $\tau_0^0=0$ and $\tau_{m+1}^0=1$.
\end{assumption}

\begin{assumption}\label{A4_bai}
For $i=1,\ldots,m$, the magnitude of breaks satisfies $\gamma_{i+1}^0 - \gamma_{i}^0 = \nu_T \delta_i,$
where $\gamma_1^0$ and $\delta_i\neq0$ do not depend on $T$. One of the following two cases holds.
\begin{enumerate}[label=(\roman*), ref=\theassumption(\roman*)]
\item\label{A4_bai:fixed} In the fixed-break case, $\nu_T = 1$.
\item\label{A4_bai:shrink} In the shrinking-break case, $\left\|\delta_i\right\|=1$ for every $i$ and $\nu_T$ is a positive, non-increasing sequence in $T$ satisfying
\begin{align}
\nu_T \to 0,
\qquad
\sqrt{T}\, \nu_T / (\log T)^2 \to \infty.
\label{eq:shrink}
\end{align}
\end{enumerate}
\end{assumption}

\begin{assumption}\label{ass:regime_mle}
$\Gamma\subset\mathbb R^p$ is compact and independent of $j$ and $T$, and $\Theta\subset\mathbb R^p$ is a compact convex set whose interior contains $\Gamma$. For each regime $j=1,\ldots,m+1$, $\gamma_j^0\in\mathrm{int}(\Gamma)$. The state-space coefficient matrices $A^{\left(j\right)}$, $R^{\left(j\right)}$, $Z^{\left(j\right)}$, $H^{\left(j\right)}$, and $Q^{\left(j\right)}$ are twice continuously differentiable functions of $\gamma_j$ on $\Theta$. The log-likelihood contribution $\ell_t(\gamma)$ is twice continuously differentiable on $\Theta$ almost surely, with score $s_t\left(\gamma\right)=\partial \ell_t\left(\gamma\right)/\partial\gamma$ and Hessian $\mathcal H_t\left(\gamma\right)=\partial^2 \ell_t\left(\gamma\right)/\partial\gamma\,\partial\gamma^\prime$.

Let $\{\bar y_t\}_{t\in\mathbb Z}$ be the stationary reference process of regime $j$, generated by Model~\eqref{SS} with parameter $\gamma_j^0$ at all dates. It shares the disturbances of the observed process within regime $j$ and has independent disturbances before regime $j$ starts. Let $\bar\ell_t(\gamma)$, $\bar s_t(\gamma)$, and $\widebar{\mathcal H}_t(\gamma)$ be its log-likelihood contribution, score, and Hessian, conditional on its infinite past. We suppress the dependence of $\bar y_t$, $\bar\ell_t$, and $J$ on $j$. The following conditions hold, with $\mathbb E$ taken under this process.

\begin{enumerate}[label=(\roman*), ref=\theassumption(\roman*)]
\item\label{ass:regime_mle:i}
For all \(\gamma\in\Theta\), the transition matrix \(A\) is stable and the model implied by \(\gamma\) is strictly invertible in the sense of \citet[][Chapter~4]{HannanDeistler2012}. For piecewise-constant parameters in \(\Theta\) with a bounded number of regimes, the covariance matrices of the Gaussian one-step-ahead prediction errors are uniformly positive definite and the prediction error recursion is uniformly exponentially stable, from the stationary initialization at any starting date, uniformly over time, \(\gamma\in\Theta\), and regime boundaries.
\item\label{ass:regime_mle:ii}
For all $r>0$, let $\Gamma_r=\{\gamma\in\Gamma:\|\gamma-\gamma_j^0\|\ge r\}$. Then $\sup_{\gamma\in\Gamma_r}\mathbb E\left[\bar\ell_t(\gamma)-\bar\ell_t\left(\gamma_j^0\right)\right]<0.$
\item\label{ass:regime_mle:iv} For each fixed \(\delta\in\left(0,1\right]\),
\begin{align*}
\sup_{\substack{k_{j-1}^0\leq a<b\leq k_j^0\\ b-a\geq\delta T}}
\sup_{\gamma\in\Theta}
\left|
\frac{1}{b-a}\sum_{t=a+1}^{b}\left(\ell_t\left(\gamma\right)-\mathbb E\left[\bar\ell_t\left(\gamma\right)\right]\right)
\right|
&\overset{p}{\rightarrow}0,\\
\sup_{\substack{k_{j-1}^0\leq a<b\leq k_j^0\\ b-a\geq\delta T}}
\sup_{\gamma\in\Theta}
\left\|
-\frac{1}{b-a}\sum_{t=a+1}^{b}\mathcal H_t\left(\gamma\right)-J\left(\gamma\right)
\right\|
&\overset{p}{\rightarrow}0.
\end{align*}
Here, \(J\left(\gamma\right)=-\mathbb E\left[\widebar{\mathcal H}_t\left(\gamma\right)\right]\) is continuous on \(\Theta\), and there exist \(c_1>0\) and \(r_0>0\) such that \(\inf_{\left\|\gamma-\gamma_j^0\right\|\leq r_0}\lambda_{\min}\left(J\left(\gamma\right)\right)\geq c_1\). Both convergences also hold with \(b-a\geq n_T\) in place of \(b-a\geq\delta T\), for every \(n_T\to\infty\), when \(a=k_{j-1}^0\) or \(b=k_j^0\).
\item\label{ass:regime_mle:v}
If regressors $x_t$ are present, they satisfy the conditions in \citet[Section~4.1]{HannanDeistler2012} and have uniformly sub-Gaussian tails.
\end{enumerate}
\end{assumption}
Assumption~\ref{A1_bai} allows \(H^{(j)}\) and \(Q^{(j)}\) to be singular, which covers for example exact ARMA representations.
Assumption~\ref{A3_bai} imposes positive spacing between the break fractions, ensuring that each regime contains observations of order \(T\). Assumption~\ref{A4_bai} fixes the parameter of the first regime and allows fixed or shrinking break magnitudes. In the shrinking-break case, \(\delta_i\) has unit norm and specifies the break direction, while \(\nu_T\) tends to zero sufficiently slowly to ensure asymptotic identifiability. These spacing and break-size conditions closely follow \citet{QuPerron2007,BaiPerrson1998,BaiPerron2003} and do not require the parameter levels themselves to shrink.

Assumption~\ref{ass:regime_mle} collects the likelihood regularity conditions \citep{Hayashi2000} and the filter bounds needed for breakpoint estimation. Assumption~\ref{ass:regime_mle:i} requires stable state dynamics and strict invertibility within each regime \citep[Chapter~4]{HannanDeistler2012}. It also requires uniformly positive definite innovation covariances and a prediction-error recursion that is uniformly exponentially stable across regime changes. Numerical checks at the estimates provide a diagnostic but do not establish uniform stability. After a break, we compare the observed process with the stationary reference process driven by the same disturbances. By stability, their difference decays geometrically. In Lemma~\ref{S-L:score_basic} of the Supplement, we show that the summed score and Hessian differences are therefore bounded over each regime.
Assumption~\ref{ass:regime_mle:ii} ensures identification through the expected log-likelihood. Assumption~\ref{ass:regime_mle:iv} requires uniform laws of large numbers over long trimmed subsamples and over anchored blocks of growing length, together with a nonsingular information matrix near the true parameter. Assumption~\ref{ass:regime_mle:v} adopts the conditions on regressors in \citet[Section~4.1]{HannanDeistler2012} and adds uniformly sub-Gaussian tails. The regressors are therefore independent of the disturbances and have a nonsingular limiting second-moment matrix, so their effect on $y_t$ is identified.

This framework nests the piecewise linear regression models of \citet{BaiPerrson1998,BaiPerron2003,QuPerron2007}. It also covers ARMA and vector ARMA models, unobserved components, and dynamic factor models with stable and invertible dynamics within each regime, including specifications with stable latent seasonal or cyclical components \citep{durbin2012time}. The arguments also apply to missing observations and mixed frequencies
when the observed likelihood satisfies these assumptions. Exogenous regressors are allowed under Assumption~\ref{ass:regime_mle:v}, which covers intercepts, dummies, seasonal terms, and stationary regressors with Gaussian or bounded innovations. The assumptions rule out heavy-tailed regressors, unit roots and random-walk trends, non-Gaussian disturbances, stochastic volatility, singular prediction-error covariances, and unstable or non-invertible dynamics. Since heteroskedasticity enters only through changes in \(H^{(j)}\) and \(Q^{(j)}\) at the breakpoints, within-regime ARCH and GARCH dynamics are also not covered.

\subsection{Main theoretical results}
\label{sec:Main_theory_results}

\subsubsection{Convergence rates}
\label{rates_sub}

We first establish convergence rates. The theorem covers both cases of Assumption~\ref{A4_bai}, with $\nu_T=1$ under fixed-break magnitudes and $\nu_T$ satisfying Equation~\eqref{eq:shrink} under shrinking-break magnitudes.

\begin{theorem}[Convergence rates]
\label{thm:rates_fullbreak}
\label{thm:rates_fullbreak_shrink}
Suppose that Assumptions~\ref{A1_bai} through
\ref{ass:regime_mle} hold, that \(0<\rho<\rho_0\), and that
either \(\nu_T=1\) or \(\nu_T\to0\) satisfies Equation~\eqref{eq:shrink}. Then, for each
$i=1,\ldots,m$, with $\hat\tau_i=\hat k_i/T$, $T\nu_T^2\left(\hat{\tau}_i-\tau_i^0\right)
=
O_p\!\left(1\right)$ and, for each $j=1,\ldots,m+1$, $\sqrt{T}\left(\hat{\gamma}_j-\gamma_j^0\right)
=
O_p\!\left(1\right).$
\end{theorem}
\noindent
The proof is given in
Appendix~\ref{proof:thm:rates_fullbreak}. The break date error is $O_p(1)$ under fixed-break magnitudes and $O_p(\nu_T^{-2})$ under shrinking-break magnitudes. Because $\nu_T^{-2}=o(T)$ and each regime contains order \(T\) observations, the classification errors from estimating the breakpoints have no first-order effect on parameter inference. The following corollary gives the resulting oracle equivalence.

\begin{corollary}
\label{col:Lim_dist_param}
\label{col:Lim_dist_param_shrink}
Under the assumptions of Theorem~\ref{thm:rates_fullbreak}, for each
$j=1,\ldots,m+1$, the estimator $\hat{\gamma}_j$ has the same
asymptotic distribution as the infeasible oracle estimator
$\tilde{\gamma}_j$ obtained by maximum likelihood estimation on the true segment
$\{k_{j-1}^0+1,\ldots,k_j^0\}$.
\end{corollary}
\noindent
The proof is given in Section~\ref{S-proof:col:Lim_dist_param} of the Supplement \citep{Larsen2026supp}. Since each true segment contains a fraction of the sample bounded away from zero by Assumption~\ref{A3_bai}, the oracle estimator satisfies \(\sqrt T\left(\tilde{\gamma}_j-\gamma_j^0\right)\overset{d}{\rightarrow}V_j\) with \(V_j\) mean-zero Gaussian by the maximum likelihood theory for stable and invertible state-space models in \citet[Chapter~4]{HannanDeistler2012}, so the same holds for \(\hat{\gamma}_j\) in both the fixed-break and the shrinking-break case.

\subsubsection{Asymptotically fixed-break magnitudes}
\label{fixed_break}

We now turn to the limiting distribution of the breakpoint estimator under fixed-break
magnitudes, corresponding to $\nu_T=1$ in Assumption~\ref{A4_bai}. The following theorem
considers models in which $\alpha_t$ consists of current and lagged observations and
observed regressors in every regime. In this case, moving a candidate breakpoint changes
the regime assignment of the affected observations but not the state propagated beyond the
breakpoint. Subsequent likelihood contributions therefore coincide, up to asymptotically
negligible effects from estimating the regime parameters. This class includes piecewise
linear regressions and finite-order AR and VAR models written with the observed lags as
state.

\begin{theorem}[Asymptotic distribution of breakpoints under fixed-break magnitudes and an observed state]
\label{thm:asym_dist}
Under the conditions of Theorem~\ref{thm:rates_fullbreak} with $\nu_T=1$, suppose
additionally that in every regime $\alpha_t$ consists of current and lagged observations
and observed regressors. For each $i=1,\ldots,m$, let $\ell_t^{(i)}(\gamma)$ denote the
log-likelihood contribution at time $t\in\mathbb Z$, evaluated at $\gamma$, for a process that follows the stationary law of regime $i$ for $t\leq0$ and the equations of regime $i+1$ for $t\geq1$, with the state carried across the break. The true regime parameters are fixed as $T\to\infty$, so this process has a law independent of $T$ and of the realized sample. Define
\begin{equation}
\mathcal V^{(i)}(r)
=
\begin{cases}
\displaystyle\sum_{s=1}^{r}\Bigl(\ell_{s}^{(i)}(\gamma_i^0)-\ell_{s}^{(i)}(\gamma_{i+1}^0)\Bigr),
& r=1,2,\ldots,\\[1.2em]
0, & r=0,\\[0.4em]
\displaystyle\sum_{s=1}^{-r}\Bigl(\ell_{1-s}^{(i)}(\gamma_{i+1}^0)-\ell_{1-s}^{(i)}(\gamma_i^0)\Bigr),
& r=-1,-2,\ldots
\end{cases}
\label{eq:Wi_piecewise}
\end{equation}
Suppose further that $P(\mathcal V^{(i)}(r)=\mathcal V^{(i)}(s))=0$ for all distinct $r,s\in\mathbb Z$.
Then $\hat k_i-k_i^0
\;\overset{d}{\rightarrow}\;
\argmax_{r\in\mathbb Z}\,\mathcal V^{(i)}(r),$
where the argmax is almost surely unique.
\end{theorem}
\noindent
The proof is given in Section~\ref{S-proof:thm:asym_dist} of the Supplement. This is the classical fixed-break argmax distribution of \citet{Bai2000} and \citet{QuPerron2007}. As in these papers, it depends on unknown features of the data-generating process and gives no universal critical values.

\subsubsection{Asymptotically shrinking-break magnitudes}
\label{shrinking_break}

We now consider shrinking-break magnitudes, corresponding to $\nu_T$
satisfying Equation~\eqref{eq:shrink}. When the state is not fully observed, moving a candidate breakpoint also changes the filtered state carried into later observations. This adds a term to the local likelihood. Under shrinking breaks, this additional
term vanishes asymptotically, so the resulting limiting distribution
applies to both observed and latent states. The relevant likelihood comparisons involve local windows of order $\nu_T^{-2}$ around each true breakpoint and require a functional central limit theorem for the score and a law of large numbers for the Hessian over these windows. Because
primitive verification depends on the particular state-space
specification, we impose these directly as high-level conditions,
following common practice in the structural break literature
\citep{Bai2000,QuPerron2007}.

\begin{assumption}
\label{ass:shrink_fclt_ssm}
Let $s_t(\gamma)$ and $\mathcal H_t(\gamma)$ be the score and Hessian in Assumption~\ref{ass:regime_mle}. For each break $i=1,\ldots,m$
and $v\geq0$, define the local windows immediately before and after
$k_i^0$ by
$\mathcal I^{L}_{i,T}\left(v\right)
=
\left\{
k_i^0-\lfloor v\nu_T^{-2}\rfloor+1,
\ldots,k_i^0
\right\}$ and
$\mathcal I^{R}_{i,T}\left(v\right)
=
\left\{
k_i^0+1,\ldots,
k_i^0+\lfloor v\nu_T^{-2}\rfloor
\right\},$
so that $\mathcal I^{L}_{i,T}$ lies in regime $i$ and $\mathcal I^{R}_{i,T}$ in regime $i+1$.
Each window contains
$\lfloor v\nu_T^{-2}\rfloor$ observations.
For each $i=1,\ldots,m$, there exist positive definite matrices
$\Sigma_i$, $\Sigma_{i+1}$, $J_i$, and $J_{i+1}$ such that the
following conditions hold.
\begin{enumerate}[label=(\roman*), ref=\theassumption(\roman*)]
\item\label{ass:shrink_fclt_ssm:i}
For each fixed $M<\infty$, jointly in
$\mathbb D\left(\left[0,M\right],\mathbb R^{2p}\right)$,\footnote{For an interval $I\subseteq\mathbb R$,
$\mathbb D(I,\mathbb R^q)$ denotes the standard space of
$\mathbb R^q$-valued functions that are right-continuous and have left
limits. See \citet[Section~2]{Whitt2007MartingaleFCLT} for a formal
treatment.}
\begin{align}
\nu_T
\sum_{t\in\mathcal I^{R}_{i,T}\left(v\right)}
s_t\left(\gamma_{i+1}^0\right)
&\overset{d}{\rightarrow}
\Sigma_{i+1}^{1/2}\mathbf B_{i+1}\left(v\right),
\label{eq:fclt_right}
\\
\nu_T
\sum_{t\in\mathcal I^{L}_{i,T}\left(v\right)}
s_t\left(\gamma_i^0\right)
&\overset{d}{\rightarrow}
\Sigma_i^{1/2}\mathbf B_i\left(v\right),
\label{eq:fclt_left}
\end{align}
where $\mathbf B_i$ and $\mathbf B_{i+1}$ are independent
$p$-dimensional standard Brownian motions.
\item\label{ass:shrink_fclt_ssm:ii}
For every $0<\varepsilon<M<\infty$, uniformly over
$v\in\left[\varepsilon,M\right]$,
\begin{align}
\frac{1}{\left\lfloor v\nu_T^{-2}\right\rfloor}
\sum_{t\in\mathcal I^{R}_{i,T}\left(v\right)}
\left(
-\mathcal H_t\left(\gamma_{i+1}^0\right)
\right)
&\xrightarrow{p}
J_{i+1},
\label{eq:info_limit_right}
\\
\frac{1}{\left\lfloor v\nu_T^{-2}\right\rfloor}
\sum_{t\in\mathcal I^{L}_{i,T}\left(v\right)}
\left(
-\mathcal H_t\left(\gamma_i^0\right)
\right)
&\xrightarrow{p}
J_i.
\label{eq:info_limit_left}
\end{align}
\end{enumerate}
\end{assumption}
\noindent Assumption~\ref{ass:shrink_fclt_ssm:i} controls the local score and Assumption~\ref{ass:shrink_fclt_ssm:ii} the local curvature of the likelihood. By Lemma~\ref{S-L:score_basic} of the Supplement, the observed and reference scores and Hessians differ by $O_p(1)$ over each regime, so the conditions can equivalently be stated for the reference process. Under correct specification, the information equality then gives \(\Sigma_i=J_i\). We state the two matrices separately, since they are estimated separately in Section~\ref{CI_construct}. Together, these conditions yield the local likelihood expansion in the following theorem.

\begin{theorem}[Local likelihood limit under shrinking-break magnitudes]
\label{thm:ssm_local_shrink}
Suppose that Assumptions~\ref{A1_bai} through \ref{ass:shrink_fclt_ssm} hold, that $0<\rho<\rho_0$, and that $\nu_T$ satisfies Equation~\eqref{eq:shrink}. For each $i=1,\ldots,m$ and each fixed $M<\infty$, define, for $z\in\left[-M,M\right]$,
\begin{align}
\mathcal G_{T,i}\left(z\right)
&:=
\ell_T\left(\hat{k}_1,\ldots,\hat{k}_{i-1}, k_i^0+\left\lfloor z\nu_T^{-2}\right\rfloor, \hat{k}_{i+1},\ldots,\hat{k}_m\right)\\
& \quad \; 
-
\ell_T\left(\hat{k}_1,\ldots,\hat{k}_{i-1}, k_i^0, \hat{k}_{i+1},\ldots,\hat{k}_m\right).
\label{eq:local_likelihood_process}
\end{align}
Thus, $\mathcal G_{T,i}(z)$ is the change in the profile
log-likelihood obtained by moving the $i$th breakpoint from its true
value by the signed displacement
$\lfloor z\nu_T^{-2}\rfloor$, while keeping the remaining
estimated breakpoints fixed. Then $\mathcal G_{T,i} \overset{d}{\rightarrow} \mathcal G^{(i)}$
in $\mathbb D\left(\left[-M,M\right],\mathbb R\right)$, where
\begin{align}
\mathcal G^{(i)}\left(z\right)
&=
\begin{cases}
\delta_i^\prime \Sigma_{i+1}^{1/2} \mathbf{B}_{i+1}\left(z\right)
- \displaystyle\frac{1}{2}z\,\delta_i^\prime J_{i+1}\delta_i, & z>0, \\[0.1cm]
0, & z=0, \\[0.1cm]
\delta_i^\prime \Sigma_i^{1/2} \mathbf{B}_i\left(-z\right)
+ \displaystyle\frac{1}{2}z\,\delta_i^\prime J_i\delta_i, & z<0.
\end{cases}
\label{eq:Lambda_i_def_ssm}
\end{align}
with $\delta_i$ as in Assumption~\ref{A4_bai} and $\Sigma_i$, $\Sigma_{i+1}$, $J_i$, $J_{i+1}$, $\mathbf{B}_i$, and $\mathbf{B}_{i+1}$ as in Assumption~\ref{ass:shrink_fclt_ssm}.
\end{theorem}
\noindent
The proof is given in
Appendix~\ref{proof:thm:ssm_local_shrink}.

\begin{theorem}[Breakpoint distribution under shrinking-break magnitudes]
\label{thm:ssm_break_shrink}
Suppose that the conditions of
Theorem~\ref{thm:ssm_local_shrink} hold. Then, for each $i=1,\ldots,m$,
\begin{align}
\nu_T^2\left(\hat{k}_i-k_i^0\right)
&\overset{d}{\rightarrow}
\argmax_{z\in\mathbb R} \;
\mathcal G^{(i)}\left(z\right).
\label{eq:break_argmax_ssm}
\end{align}
\end{theorem}
\noindent
The proof is given in
Appendix~\ref{proof:thm:ssm_break_shrink}. Theorem~\ref{thm:ssm_break_shrink} yields the two-sided Brownian-motion argmax distribution familiar from the shrinking-break literature \citep{Bai1997,Bai2000,QuPerron2007}, adapted here to the
state-space setting. The maximizer in Equation~\eqref{eq:break_argmax_ssm} is almost surely finite and unique, since on each side of zero \(\mathcal G^{(i)}(z)\) is a scaled Brownian motion with strictly negative linear drift, see \citet{Bai1997} and \citet{KimPollard1990}. The two sides of the limiting process correspond to observations from the regimes before and after the breakpoint. Under Assumption~\ref{A4_bai} the scale quantities of the two sides coincide in the limit, \(\Sigma_i=\Sigma_{i+1}\) and \(J_i=J_{i+1}\), but we estimate them separately on each side, which may improve the approximation in finite samples.

\subsubsection{Confidence interval construction}
\label{CI_construct}
Following \citet{Bai2000}, the confidence interval combines the universal local argmax limit under shrinking breaks with plug-in estimates of the model-specific scale quantities. For \(z>0\), the right side of the breakpoint, the local limit process is
\begin{align}
\mathcal G^{(i)}(z)
&=
\delta_i^\prime \Sigma_{i+1}^{1/2}\mathbf{B}_{i+1}(z)
-\frac12 z\,\delta_i^\prime J_{i+1}\delta_i
=a\,B(z)-\frac12 b\,z,
\intertext{where $B(z):=a^{-1}\delta_i^\prime\Sigma_{i+1}^{1/2}\mathbf{B}_{i+1}(z)$ is a one-dimensional standard Brownian motion, $a^2:=\delta_i^\prime\Sigma_{i+1}\delta_i$, and $b:=\delta_i^\prime J_{i+1}\delta_i$. With $\kappa := a^2/b^2$, Brownian scaling gives $\argmax_{z\ge 0}  \mathcal G^{(i)}(z)
\overset{d}{=}
\kappa Z^\star,$ with $Z^\star:=\argmax_{u\geq0}\left(B(u)-\tfrac12u\right)$, and the same representation holds for \(z<0\) with the quantities of regime \(i\) in place of those of regime \(i+1\). The asymptotic distribution of \(\nu_T^2\para{\hat k_i-k_i^0}\) is therefore determined by $Z^\star$ on each side and by the scale quantities $b$ and $\kappa$ of the two adjacent regimes, which we now estimate. Let \(\hat\gamma_i\) and \(\hat\gamma_{i+1}\) denote the maximum likelihood estimators in regimes \(i\) and \(i+1\) and, provided that \(\hat\gamma_i\neq\hat\gamma_{i+1}\), define $\hat\nu_i:=\left\|\hat\gamma_{i+1}-\hat\gamma_i\right\|$ and $\hat\delta_i:=\para{\hat\gamma_{i+1}-\hat\gamma_{i}}/\hat\nu_i$. Define the observed information estimator}
\hat J_{i+1}
&:=
-\frac{1}{\hat k_{i+1}-\hat k_i}
\sum_{t=\hat k_i +1}^{\hat k_{i+1}}
\frac{\partial^2\ell_t\para{\hat\gamma_{i+1}}}{\partial\gamma\,\partial\gamma^\prime},
\label{eq:Jhat_obsinfo}
\intertext{and, with $\hat s_t\para{\hat\gamma_{i+1}}:=\partial\ell_t\para{\hat\gamma_{i+1}}/\partial\gamma$ and $\hat\Omega_{i+1}(l):=(\hat k_{i+1}-\hat k_i)^{-1}\sum_{t=\hat k_i+1+l}^{\hat k_{i+1}}\hat s_t\para{\hat\gamma_{i+1}}\hat s_{t-l}\para{\hat\gamma_{i+1}}^\prime$ for $l=0,\ldots,M_T$, the long-run covariance estimator}
\hat\Sigma_{i+1}
&:=
\hat\Omega_{i+1}(0)
+
\sum_{l=1}^{M_T}w_{l,M_T}
\left\{
\hat\Omega_{i+1}(l)
+
\hat\Omega_{i+1}(l)^\prime
\right\},
\label{eq:Sigmahat_HAC}
\end{align}
where $w_{l,M_T}$ are HAC kernel weights and the bandwidth satisfies $M_T\to\infty$, $M_T/T^{1/4}\to0$, and $M_T/(T\nu_T^2)\to0$ \citep{NeweyWest}. 
Under correct specification \(\kappa=1/b\). Set $\hat b_{i,R}:=\hat\delta_i^\prime \hat J_{i+1}\hat\delta_i$ and $\hat\kappa_{i,R} := (\hat\delta_i^\prime \hat\Sigma_{i+1}\hat\delta_i) / (\hat\delta_i^\prime \hat J_{i+1}\hat\delta_i)^2$,
and define \(\hat b_{i,L}\) and \(\hat\kappa_{i,L}\) analogously from \(\hat\Sigma_i\), \(\hat J_i\), and the observations of regime \(i\). Consistency of these estimators follows from Lemma~\ref{S-lem:plugin_consistency} of the Supplement and its left-regime analogues, so by Theorem~\ref{thm:ssm_break_shrink} replacing the scale quantities by their estimates preserves the asymptotic validity of the intervals.

The Brownian functionals are universal and are simulated once. We draw $S$ independent pairs of one-dimensional standard Brownian motions, $B_{R,s}$ and $B_{L,s}$, on the grid $\{0,\Delta,\ldots,U\}$ with $U$ large enough that the maximum of $B_{d,s}(u)-\tfrac12u$ occurs at the boundary in a negligible fraction of draws, and let $Z_{d,s}^\star$ and $M_{d,s}^\star$ denote its location and value for $d\in\{L,R\}$. For breakpoint $i$ the simulated signed maximizing location is
\begin{align}
\hat z_{i,s}^\star
&=
\begin{cases}
\hat\kappa_{i,R}Z_{R,s}^\star,
&
\hat b_{i,R}\hat\kappa_{i,R}M_{R,s}^\star
\geq
\hat b_{i,L}\hat\kappa_{i,L}M_{L,s}^\star,
\\
-\hat\kappa_{i,L}Z_{L,s}^\star,
&
\text{otherwise},
\end{cases}
\end{align}
and with $q_{i,\alpha/2}$ and $q_{i,1-\alpha/2}$ the empirical quantiles of $\{\hat z_{i,s}^\star:s=1,\ldots,S\}$, an asymptotic $(1-\alpha)$ confidence interval for $k_i^0$ is
\begin{align}
\left[
\hat k_i-\frac{q_{i,1-\alpha/2}}{\hat\nu_i^2},
\;
\hat k_i-\frac{q_{i,\alpha/2}}{\hat\nu_i^2}
\right].
\label{eq:CI_breakpoint}
\end{align}

\subsubsection{The partial-break model}
\label{sec:partial_break_model}

A natural extension allows only some parameters to change at each breakpoint. In this partial-break model, the parameter vector consists of a common component that remains constant across regimes and a regime-specific component that can change.

\begin{assumption}\label{ass:partial_break}
For each regime $j=1,\ldots,m+1$, the parameter vector can be written as $\gamma_j=\left(\psi_j^\prime,\theta_j^\prime\right)^\prime\in\Gamma\subset\mathbb R^p$ with $p=p_\psi+p_\theta$, and the regime parameters satisfy the linear constraints $\psi_1=\cdots=\psi_{m+1}$. Equivalently, $\left(\gamma_1^\prime,\ldots,\gamma_{m+1}^\prime\right)^\prime=\Pi\omega$ for the free parameter $\omega=\left(\psi^\prime,\theta_1^\prime,\ldots,\theta_{m+1}^\prime\right)^\prime$ and a fixed matrix $\Pi$ of full column rank, as for the constrained systems in \citet[Section~4.3]{HannanDeistler2012}. The true parameters satisfy the same constraints, so that $\gamma_j^0=\left(\psi^{0\prime},\theta_j^{0\prime}\right)^\prime$, and the restricted parameter space is
\[
\Gamma^{\mathrm{par}}:=\left\{\left(\gamma_1,\ldots,\gamma_{m+1}\right)\in\Gamma^{m+1}:\psi_1=\cdots=\psi_{m+1}\right\}.
\]
\end{assumption}

Assumption~\ref{ass:partial_break} adapts the partial structural change specification of \citet{BaiPerrson1998} to the state-space likelihood setting. Since Assumption~\ref{ass:regime_mle} holds in every regime, the information matrix of the free parameter $\omega$ is positive definite, which is the condition for constrained estimation in \citet[Section~4.3]{HannanDeistler2012}. Since $\psi^0$ is common to all regimes, the break directions take the form $\delta_i=\left(0^\prime,\delta_{\theta,i}^\prime\right)^\prime$. The next theorem gives the convergence rates for fixed and shrinking breaks.

\begin{theorem}[Rates in the partial-break model]\label{thm:rates_partialbreak}
Suppose that Assumptions~\ref{A1_bai} through~\ref{ass:regime_mle} and Assumption~\ref{ass:partial_break} hold, that $0<\rho<\rho_0$, and that either $\nu_T=1$ or $\nu_T\to0$ satisfies Equation~\eqref{eq:shrink}. Let $\hat k_1,\ldots,\hat k_m\in\mathcal K_\rho$ and $(\hat\gamma_1,\ldots,\hat\gamma_{m+1})\in\Gamma^{\mathrm{par}}$ denote the breakpoint and parameter maximum likelihood estimators. Then, for each $i=1,\ldots,m$, $T\nu_T^2\left(\hat\tau_i-\tau_i^0\right)=O_p(1)$. Moreover, $\sqrt T\left(\hat\psi-\psi^0\right)=O_p(1)$ and $\sqrt T\left(\hat\theta_j-\theta_j^0\right)=O_p(1)$ for $j=1,\ldots,m+1$.
\end{theorem}

The proof is given in Section~\ref{S-proof:thm:rates_partialbreak} of the Supplement. As in Corollary~\ref{col:Lim_dist_param}, replacing the true partition by the estimated one is asymptotically negligible, so inference on both $\psi^0$ and $\theta_j^0$ is unaffected by breakpoint estimation.

Because $\hat\psi$ is $\sqrt T$-consistent and the local window around each breakpoint contains only order $\nu_T^{-2}=o(T)$ observations, estimating the common component does not affect the local likelihood. The breakpoint limit therefore depends only on the changing parameters, as the next theorem shows.

\begin{theorem}[Breakpoint distribution in the partial-break model]\label{thm:dist_partialbreak}
Suppose that the conditions of Theorem~\ref{thm:rates_partialbreak} hold with $\nu_T\to0$ satisfying Equation~\eqref{eq:shrink}, and that Assumption~\ref{ass:shrink_fclt_ssm} holds. Then, for each $i=1,\ldots,m$, $\nu_T^2\left(\hat k_i-k_i^0\right)\xrightarrow{d}\operatorname{argmax}_{z\in\mathbb R}\mathcal G^{(i)}(z)$, where $\mathcal G^{(i)}$ is the process in Theorem~\ref{thm:ssm_local_shrink} with $\delta_i=(0^\prime,\delta_{\theta,i}^\prime)^\prime$. The confidence intervals of Section~\ref{CI_construct} therefore remain valid in the partial-break model, with \(\hat\delta_i=\left(0^\prime,\left(\hat\theta_{i+1}-\hat\theta_i\right)^\prime\right)^\prime\).
\end{theorem}

The proof is given in Section~\ref{S-proof:thm:rates_partialbreak} of the Supplement.

\section{Selecting the number of breakpoints}
\label{m_selection}
The number of breakpoints is rarely known a priori and must be selected from the data. We consider information criteria and sequential testing.

\subsection{Information criteria}\label{BIC}

Following \citet{Yao1988} and \citet{Bai2000}, let $\ell_T\para{\hat k_1,\ldots,\hat k_m}$ denote the maximized profile log-likelihood at the estimated partition for a model with $m$ breakpoints, and define
\begin{align}
\operatorname{BIC}\para{m}
&=
-\ell_T\para{\hat k_1,\ldots,\hat k_m}
+
m\,g\para{T},
\label{eq:IC_SS}
\intertext{where $T$ is the sample size and $g\para{T}$ is a positive penalty sequence. Let $M$ denote the user-specified maximum number of breakpoints. We select the number of breakpoints as}
\hat m
&=
\argmin_{0\le m\le M}\operatorname{BIC}\para{m}.
\label{eq:BIC_selection}
\end{align}
Theorem \ref{thm:BIC} establishes the consistency of this selection rule.

\begin{theorem}\label{thm:BIC}
Suppose that Assumptions \ref{A1_bai}--\ref{ass:regime_mle} hold, with either $\nu_T=1$ or $\nu_T\to0$ satisfying Equation \eqref{eq:shrink}. Let $M\in \mathbb N$ be fixed and satisfy $m^0\leq M$, and let $0<\rho<\min\left\{\rho_0,\tfrac{1}{M+1}\right\}$. If $\frac{g\para{T}}{T\nu_T^2}\to0$ and $\frac{g\para{T}}{\log T}\to\infty$,
then $\hat m\overset{p}{\to}m^0.$
\end{theorem}
\noindent The proof is given in Section~\ref{S-proof:thm:BIC} of the Supplement. The same result holds in the partial-break model of Section~\ref{sec:partial_break_model} when Assumption~\ref{ass:partial_break} also holds and \(\ell_T\) in Equation~\eqref{eq:IC_SS} is the profile log-likelihood maximized over \(\Gamma^{\mathrm{par}}\).

The criterion differs from the conventional BIC in two respects. First, following \citet{Bai2000}, the penalty is proportional to the number of breakpoints. Second, the penalty grows faster than $\log T$. Our proof bounds the gain in the maximized log-likelihood from redundant breakpoints by $O_p\para{\log T}$, whereas omitting a true breakpoint lowers it by order $T\nu_T^2$, so a penalty between these two rates separates the two cases. We use the penalty $g\para{T}
=
\log T\log\log T,$
which satisfies both conditions of Theorem~\ref{thm:BIC} since it is $o\para{T\nu_T^2}$. In finite samples the additional factor $\log\log T$ makes the criterion more conservative than the conventional BIC, particularly when the breaks are weak.

\subsection{Testing for breakpoints}\label{sec:testing}
Alternatively, the number of breakpoints can be selected by sequential likelihood-ratio testing. The procedure follows \citet{BaiPerrson1998,BaiPerron2003} and \citet{QuPerron2007}, with their objective functions replaced by the Gaussian state-space log-likelihood, and builds on the theory of tests with nuisance parameters present only under the alternative \citep{Andrews1993,AndrewsPloberger1994}. We develop two tests and a sequential selection rule for $m\in\{0,1,\ldots,M\}$, where $M$ is a user-specified upper bound, for the full-break model and state the partial-break versions after each result. None of the limiting distributions has a closed form, but those of the first two tests depend only on $\rho$, the number of changing parameters, and the number of breaks under test, so their quantiles can be simulated once from Brownian bridge paths and reused across applications. The limit of the sequential procedure also depends on the estimated regime lengths through the trimming, so its quantiles are simulated for each application.

\subsubsection{Test of no breakpoints against \(m\) breakpoints}
\label{sec:supLR}
The null hypothesis of no breakpoints is \(H_0\colon m^0=0\), in which all observations are generated by a common parameter \(\gamma^0\). The alternative is \(H_1\colon m^0=m\), with \(\gamma_j^0\neq\gamma_{j+1}^0\) for \(j=1,\ldots,m\). The likelihood-ratio statistic takes the supremum of twice the log-likelihood improvement from imposing \(m\) breaks over the admissible partitions \(\mathcal K_\rho\).

\begin{theorem}[Null distribution of the state-space sup LR test]
\label{thm:supLR_SS}
Consider the full-break model. Suppose \(H_0\) holds, Model~\eqref{SS}
is correctly specified at
\(\gamma^0\in\operatorname{int}\left(\Gamma\right)\), and
Assumptions~\ref{A1_bai} and
\ref{ass:regime_mle} hold with \(m=0\). Fix \(m\geq1\) and
\(\rho\in\left(0,\frac{1}{m+1}\right)\). Let
\(\ell_T\left(k\right)\) denote the maximized log-likelihood under
the candidate partition \(k\), and let
\(\ell_T\left(\varnothing\right)\) denote the maximized no-break
log-likelihood. Define
$
\sup LR_T\left(m,\rho\right)
:=
\sup_{k\in\mathcal K_\rho}
2\left\{
\ell_T\left(k\right)
-
\ell_T\left(\varnothing\right)
\right\}.
$
With the conventions \(\tau_0=0\) and \(\tau_{m+1}=1\), let
\[
\mathcal T_\rho
:=
\left\{
\left(\tau_1,\ldots,\tau_m\right)\in\left(0,1\right)^m
\mathrel{}\middle|\mathrel{}
\tau_j-\tau_{j-1}\geq\rho
\text{ for }j=1,\ldots,m+1
\right\}.
\]
Then
\[
\sup LR_T\left(m,\rho\right)
\overset{d}{\rightarrow}
\sup_{\tau\in\mathcal T_\rho}
\sum_{j=1}^{m+1}
\frac{
\left\|
\mathbb B_p(\tau_j)
-
\mathbb B_p(\tau_{j-1})
\right\|^2
}{
\tau_j-\tau_{j-1}
},
\]
where
\(\mathbb B_p\left(s\right)=\mathbf B_p\left(s\right)-s\mathbf B_p\left(1\right)\),
\(s\in\left[0,1\right]\), is a \(p\)-dimensional standard Brownian
bridge.
\end{theorem}
\noindent The proof is given in Section~\ref{S-proof:thm:supLR_SS} of the Supplement. The quantiles are obtained by evaluating the supremum functional by discrete search over \(\mathcal T_\rho\). In the partial-break model of Section~\ref{sec:partial_break_model}, where \(\ell_T\left(k\right)\) is maximized over \(\Gamma^{\mathrm{par}}\), the same limit holds with \(p\) replaced by \(p_\theta\).

\subsubsection{Test of no breakpoints against an unknown number of breakpoints}
\label{sec:DM}
We next consider \(H_0\colon m^0=0\) against the composite alternative \(H_1\colon m^0\in\{1,2,\ldots,M\}\), which permits any number of breakpoints up to the upper bound \(M\). The test combines the \(\sup LR\) statistics from Section~\ref{sec:supLR} across values of \(m\) into a single statistic and is the state-space analogue of the double-maximum test.

\begin{theorem}[Null distribution of the state-space double-maximum test]
\label{thm:DM_SS}
Under the conditions of Theorem~\ref{thm:supLR_SS}, let \(M\) be fixed and \(\rho\in\left(0,\frac{1}{M+1}\right)\), and define the double-maximum statistic $DM_T\left(M,\rho\right)
:=
\max_{1\le m\le M}
\sup LR_T\left(m,\rho\right).$
Then
\[
DM_T\left(M,\rho\right)
\overset{d}{\rightarrow}
\max_{1\leq m\leq M}
\sup_{\tau\in\mathcal T_\rho\left(m\right)}
\sum_{j=1}^{m+1}
\frac{
\left\|
\mathbb B_p(\tau_j)-\mathbb B_p(\tau_{j-1})
\right\|^2
}{
\tau_j-\tau_{j-1}
},
\]
where \(\mathcal T_\rho\left(m\right)\) is the trimmed partition set of Theorem~\ref{thm:supLR_SS} for \(m\) breaks and \(\mathbb B_p\) is the \(p\)-dimensional standard Brownian bridge.
\end{theorem}
\noindent The proof is given in Section~\ref{S-proof:thm:DM_SS} of the Supplement. As for the \(\sup LR\) test, the same limit holds in the partial-break model with \(p\) replaced by \(p_\theta\).

\subsubsection{Sequential testing}\label{sec:sequential_testing}
The number of breakpoints can also be selected sequentially. Suppose the model with \(b\) breakpoints has been estimated, yielding the partition $
0<\hat k_1^{(b)}<\cdots<\hat k_b^{(b)}<T.$
The null hypothesis is \(H_0\colon m^0=b\), under which the \(b\)-break model is correctly specified, and the alternative is \(H_1\colon m^0=b+1\). Holding the estimated breakpoint locations fixed, the alternative is evaluated by inserting a single additional breakpoint at every admissible location across the $b+1$ regimes, with trimming so that no candidate creates asymptotically vanishing subsegments.

\begin{theorem}[Null distribution of the sequential test]
\label{thm:SEQ_SS}
Suppose \(H_0\colon m^0=b\) holds, Model~\eqref{SS} is correctly specified in every regime, and Assumptions~\ref{A1_bai} through \ref{ass:regime_mle} hold, with either \(\nu_T=1\) or \(\nu_T\to0\) satisfying Equation~\eqref{eq:shrink}. Let \(b\) be fixed, let \(0<\rho<\min\{\rho_0,1/2\}\) with \(\tau_j^0-\tau_{j-1}^0\neq2\rho\) for \(j=1,\ldots,b+1\), and let \(h=\lfloor\rho T\rfloor\). Let \(\mathcal E^0:=\left\{j\colon\tau_j^0-\tau_{j-1}^0>2\rho\right\}\) denote the regimes long enough to be split. For each regime \(j=1,\ldots,b+1\), define the local admissible set
\begin{align}
\mathcal A_{j,\rho}^{(b)}
:=
\left\{
a\colon
\hat k_{j-1}^{(b)}+h
\le a \le
\hat k_j^{(b)}-h
\right\}, \label{Eq:A_rho1}
\end{align}
and for \(a\in\mathcal A_{j,\rho}^{(b)}\), let $\hat k^{(b)}(j,a)
:=
\left(\hat k_1^{(b)},\ldots,\hat k_{j-1}^{(b)},a,\hat k_j^{(b)},\ldots,\hat k_b^{(b)}\right)$ denote the partition obtained by inserting \(a\) into regime \(j\). Define the sequential likelihood-ratio statistic
\begin{align}
SEQ_T\left(b+1\mid b,\rho\right)
&:=
\max_{j\colon\mathcal A_{j,\rho}^{(b)}\neq\varnothing}
\sup_{a\in\mathcal A_{j,\rho}^{(b)}}
2\left[
\ell_T\left(\hat k^{(b)}(j,a)\right)
-
\ell_T\left(\hat k^{(b)}\right)
\right].
\end{align}
Then
\[
SEQ_T\left(b+1\mid b,\rho\right)
\overset{d}{\rightarrow}
\max_{j\in\mathcal E^0}
\sup_{\tau\in\left[\epsilon_j,1-\epsilon_j\right]}
\frac{\left\|\mathbb B_{j,p}(\tau)\right\|^2}{\tau\left(1-\tau\right)},
\]
where $\epsilon_j:=\frac{\rho}{\tau_j^0-\tau_{j-1}^0}$ and \(\mathbb B_{j,p}\), \(j\in\mathcal E^0\), are independent \(p\)-dimensional standard Brownian bridges.
\end{theorem}
\noindent The proof, which shows that each local likelihood ratio is asymptotically equivalent under \(H_0\) to a no-break \(\sup LR\) test on the corresponding regime, is given in Section~\ref{S-proof:thm:SEQ_SS} of the Supplement. Unlike \citet{BaiPerrson1998} and \citet{QuPerron2007}, who trim by a fraction of each regime, we trim by the minimum regime length \(h\) used in estimation, so the test only compares partitions that the estimator can produce. Their fraction gives a limit free of the regime lengths but allows subsegments of a few observations in short regimes, where a likelihood with regime-specific variances is poorly behaved. With trimming by \(h\), the critical value is obtained by simulating independent \(p\)-dimensional Brownian bridges, one for each regime that can be split, with \(\epsilon_j\) replaced by its consistent estimate \(h/(\hat k_j^{(b)}-\hat k_{j-1}^{(b)})\), which is asymptotically valid since the limit is continuous in \(\epsilon_j\). A regime with fewer than \(2h\) observations cannot be split, and by Theorem~\ref{thm:rates_fullbreak} these are the regimes outside \(\mathcal E^0\) with probability approaching one. If no regime can be split, the null is not rejected. In the partial-break model, where \(\ell_T\) is maximized over \(\Gamma^{\mathrm{par}}\), the same limit holds with \(p\) replaced by \(p_\theta\), and Theorem~\ref{thm:rates_partialbreak} takes the place of Theorem~\ref{thm:rates_fullbreak}.

The resulting selection procedure is the state-space analogue of the ``$DM+SEQ$'' rule of \citet{BaiPerron2003} and \citet{QuPerron2007}. 
Following their recommendation, the procedure starts from the double-maximum test rather than from a test of no break against one break.
When, for example, a parameter rises and later reverts, a single-break alternative is misspecified and the test may have low power. We first test $H_0\colon m^0=0$ with $DM_T(M,\rho)$ and set $\hat m=0$ if the null is not rejected. Otherwise, starting from $b=1$, we estimate the global model with $b$ breakpoints, allowing all breakpoint locations to vary, and test $H_0\colon m^0=b$ with $SEQ_T(b+1\mid b,\rho)$. If this null is not rejected or $b=M$, we set $\hat m=b$, and otherwise we increase $b$ by one and repeat the test.

\section{Algorithm}
\label{Algo}
\begin{algorithm}[t]
\caption{Iterative breakpoint search}
\label{alg:SSbreak}
\footnotesize

\KwIn{Number of breakpoints $m$, trimming parameter $\rho$, profile log-likelihood $\ell_T(\cdot)$}
\KwOut{Estimated breakpoints $\{\hat k_1,\ldots,\hat k_m\}$ and associated parameter estimates}

Set $h=\lfloor \rho T \rfloor$ and define the baseline admissible set
$A_0:=\{h,\ldots,T-h\}.$

\textbf{Step 1: Sequential initialization}

Estimate the first breakpoint by
\[
\tilde k_1=\argmax_{k_1\in A_0}\ \ell_T(k_1).
\]

\For{$i=2$ \KwTo $m$}{
Define the admissible set $A_i
:=
A_0\setminus
\bigcup_{r=1}^{i-1}\left\{\tilde k_r-h+1,\ldots,\tilde k_r+h-1\right\}
$ and
estimate the $i$th breakpoint
\[
\tilde k_i
=
\argmax_{k_i\in A_i}
\ \ell_T\left(\tilde k_1,\ldots,\tilde k_{i-1},k_i\right).
\]
}

\textbf{Step 2: Coordinate-wise re-estimation}

\Repeat{the breakpoint vector no longer changes or a maximum number of iterations is reached}{
\For{$i=1$ \KwTo $m$}{
Define the admissible set $A_i^\ast
:=
A_0\setminus
\bigcup_{r=1,\ r\neq i}^{m}\left\{\tilde k_r-h+1,\ldots,\tilde k_r+h-1\right\}$ and update the $i$th breakpoint
\[
\tilde k_i
=
\argmax_{k_i\in A_i^\ast}
\ \ell_T\left(\tilde k_1,\ldots,\tilde k_{i-1},k_i,\tilde k_{i+1},\ldots,\tilde k_m\right).
\]
}
}
Set $\para{\hat k_1,\ldots,\hat k_m}=\para{\tilde k_1,\ldots,\tilde k_m}$
and obtain the estimated parameters. 
\end{algorithm}
The breakpoint estimator maximizes the profile log-likelihood $\ell_T(k)$ over $k\in\mathcal K_\rho$. Exhaustive search requires evaluating $\ell_T(k)$ for $O(T^m)$ candidate partitions, which is computationally infeasible even for moderate sample sizes. In the least-squares setting of \citet{BaiPerron2003}, the sum of squares is a sum of segment-specific contributions that can be evaluated independently, which permits dynamic programming with $O(T^2)$ cost. This decomposition is not available in the state-space setting, since the log-likelihood is evaluated by a single Kalman filter recursion and the filtered state entering a segment depends on the observations and system matrices in the preceding segments.

We therefore use the iterative search in Algorithm~\ref{alg:SSbreak}, which combines sequential initialization with coordinate-wise refinement.  Here \(h=\lfloor \rho T \rfloor\) is the minimum admissible distance between neighboring breakpoints and between a breakpoint and the sample boundaries. Each update is a one-dimensional search over at most \(T\) locations, so a pass through all \(m\) breakpoints requires \(O(Tm)\) evaluations. Ties are resolved by keeping the current breakpoint, so the profile log-likelihood strictly increases with every move, and since the set of admissible partitions is finite, the algorithm stops after finitely many iterations. If an early breakpoint leaves no admissible location for a later one in Step~1, we restart from the equally spaced partition \(\lfloor iT/(m+1)\rfloor\), \(i=1,\ldots,m\), which is admissible since \(\rho<1/(m+1)\). Convergence before the iteration limit gives a maximum with respect to each coordinate but does not guarantee the global maximizer studied in Section~\ref{Theory}.

\section{Simulation studies}
\label{Simulation}
We consider two sets of designs. The first is a mean model with two breaks and possible changes in the error variance, which allows direct comparison with \citet{BaiPerrson1998,BaiPerron2003}. The second consists of piecewise ARMA processes. Pure autoregressive designs permit direct comparison, pure moving average designs allow the regression benchmark to recover mean breaks but not moving average parameters, and the ARMA designs fall outside the conditions of \citet[][p.~9]{BaiPerron2003}. \citet{BardetKengneWintenberger2012} estimate multiple breaks in ARMA models without break-date confidence intervals, and \citet{Ling2016} treats a single break. Neither provides tests for the number of breaks, so we use \citet{BaiPerron2003}, the standard method in applied work, as the benchmark.

The models are estimated by maximum likelihood using the Kalman filter, implemented in \texttt{R} with computationally intensive components in \texttt{C++} through \texttt{Rcpp} \citep{rcpp}.\footnote{The Monte Carlo replications were run at the
\href{https://phys.au.dk/forskning/faciliteter/cscaa/}{Centre for Scientific Computing Aarhus (CSCAA)}.} Breakpoints are estimated with Algorithm~\ref{alg:SSbreak}, with minimum regime length $h=30$ and at most $M=3$ breakpoints. Parameter and breakpoint estimates impose the true number of breaks, all tests use a 5\% significance level, and the 95\% confidence intervals use shrinking-break asymptotics. The results for the same designs without breakpoints are reported in Section~\ref{S-sec:supp_simulations} of the Supplement.

The \citet{BaiPerron2003} estimator is computed with \texttt{mbreaks} \citep{NguyenYamamotoPerron2024mbreaks}, using its HAC correction with first-order autoregressive prewhitening, automatic bandwidth selection, and a quadratic spectral kernel \citep{Andrews1991}. The two methods select the number of breakpoints differently. Our BIC is the modified criterion of Section~\ref{m_selection} applied to the state-space log-likelihood, whereas for \texttt{mbreaks} we use the BIC of \citet{Yao1988}, applied to the sum of squared residuals. Our SEQ selection begins with the double-maximum test, whereas the sequential procedure in \texttt{mbreaks} begins with a test of no break against one break. 
\subsection{Mean model}
The data-generating process is
\begin{align}
y_t &= \mu_j + e_t,
\qquad e_t \overset{i.i.d.}{\sim} \mathcal{N}\para{0,\sigma_j^2},
\end{align}
for $j=1,2,3$, with breaks at $k_1=100$ and $k_2=200$ and regime means $\para{\mu_1,\mu_2,\mu_3}=\para{0.40,0.80,0.40}$. The first specification sets $\sigma_j=0.35$ in every regime and the second sets $\para{\sigma_1,\sigma_2,\sigma_3}=\para{0.20,0.50,0.20}$, both with $T=300$ and 2000 Monte Carlo replications.

With constant variance, maximizing the Gaussian likelihood is equivalent to minimizing the sum of squared residuals, so both methods target the same partition. Since \citet{BaiPerron2003} find this partition exactly by dynamic programming, any disagreement shows that our iterative algorithm has not reached the global maximum. The first panel of Table~\ref{tab:mean_models_m2} shows nearly identical estimates. The methods select the same breakpoints in 1998 of 2000 replications, and in the remaining two the iterative search stops at a coordinate-wise local maximum. The state-space BIC selects two breakpoints in $99.8\%$ of the replications and the \citet{BaiPerron2003} BIC in $98\%$, with coverage close to the nominal level for both methods. 

\begin{table}[!htbp]
\centering
\scriptsize
\setlength{\tabcolsep}{1.2pt}
\renewcommand{\arraystretch}{1.3}
\begin{adjustbox}{max width=\linewidth,max height=0.99\textheight,keepaspectratio}
\begin{tabular}{l l c c c c c c c c c c c c c c c c c c c c c}
\toprule
 &  & \multicolumn{8}{c}{Parameters} & \multicolumn{4}{c}{BIC: $P(\widehat{m}=m)$} & \multicolumn{4}{c}{SEQ: $P(\widehat{m}=m)$} & DM & \multicolumn{2}{c}{Coverage} &  \\
\cmidrule(lr){3-10}
\cmidrule(lr){11-14}
\cmidrule(lr){15-18}
\cmidrule(lr){19-19}
\cmidrule(lr){20-21}
DGP & Method & $k_1$ & $k_2$ & $\mu_1$ & $\mu_2$ & $\mu_3$ & $\sigma_1$ & $\sigma_2$ & $\sigma_3$ & 0 & 1 & 2 & 3 & 0 & 1 & 2 & 3 & Reject & CI 1 & CI 2 & Hit & Imp \\
\midrule
Constant $\sigma$
& True & 100 & 200 & 0.40 & 0.80 & 0.40 & 0.35 & - & - &  &  &  &  &  &  &  &  &  &  &  &&  \\
& SS & 100.1 & 200.2 & 0.40 & 0.81 & 0.40 & 0.35 & - & - & 0.00 & 0.00 & 1.00 & 0.00 & 0.00 & 0.00 & 0.96 & 0.04 & 1.00 & 0.93 & 0.93 & 1998 & 0 \\
&  & (4.6) & (4.5) & (0.04) & (0.04) & (0.04) & (0.01) &  &  &  &  &  &  &  &  &  &  &  & [91.8, 108.4] & [191.8, 208.3] &  & \\
& BP & 100.1 & 200.2 & 0.40 & 0.81 & 0.40 & 0.35 & - & - & 0.00 & 0.00 & 0.98 & 0.02 & 0.00 & 0.00 & 0.91 & 0.09 & 1.00 & 0.94 & 0.94 &  &\\
&  & (4.6) & (4.5) & (0.04) & (0.04) & (0.04) & (0.01) &  &  &  &  &  &  &  &  &  &  &  & [91.8, 110.4] & [191.8, 209.4] & & \\
\addlinespace
Breaks in $\sigma$
& True & 100 & 200 & 0.40 & 0.80 & 0.40 & 0.20 & 0.50 & 0.20 &  &  &  &  &  &  &  &  &  &  &  &  & \\
& SS & 100.6 & 199.4 & 0.40 & 0.81 & 0.40 & 0.20 & 0.50 & 0.20 & 0.00 & 0.00 & 1.00 & 0.00 & 0.00 & 0.00 & 0.95 & 0.05 & 1.00 & 0.95 & 0.94 & 665 & 1335 \\
&  & (1.9) & (2.0) & (0.02) & (0.05) & (0.02) & (0.01) & (0.04) & (0.01) &  &  &  &  &  &  &  &  &  & [95.8, 102.9] & [197.0, 204.2] &  &\\
& BP & 103.2 & 196.5 & 0.40 & 0.82 & 0.40 & 0.21 & 0.49 & 0.21 & 0.00 & 0.00 & 0.90 & 0.10 & 0.00 & 0.00 & 0.96 & 0.04 & 1.00 & 0.94 & 0.92 &  &\\
&  & (7.1) & (6.9) & (0.02) & (0.05) & (0.02) & (0.03) & (0.04) & (0.03) &  &  &  &  &  &  &  &  &  & [86.3, 107.1] & [194.6, 214.6] & & \\
\bottomrule
\end{tabular}
\end{adjustbox}

\caption{\footnotesize Finite sample results for the mean-shift designs from 2000 Monte Carlo replications, comparing the state-space breakpoint estimator (SS) and the \cite{BaiPerron2003} estimator (BP). Reported are mean parameter estimates with standard deviations in parentheses, BIC and SEQ selection frequencies, the double-maximum test (DM) rejection rate, empirical coverage of the 95\% confidence intervals for the break dates with bracketed average bounds, ``Hit" counting replications where SS and BP agree on the break dates, and ``Imp" counting those where the SS breakpoints yield a higher state-space log-likelihood than the BP breakpoints.}
\label{tab:mean_models_m2}
\end{table}

With changes in the error variance, the state-space estimator locates the breakpoints substantially more precisely, because variance changes enter its likelihood directly, whereas the \citet{BaiPerron2003} estimator locates the breakpoints from a least-squares objective for the conditional mean. The methods agree in 665 replications, and the state-space search attains a higher state-space likelihood in every remaining replication. SEQ selects the number of breakpoints accurately under both methods, while the \citet{BaiPerron2003} BIC selects one break in 10\% of the replications. Coverage is close to the nominal level for both methods, but the state-space intervals are substantially narrower.

\subsection{ARMA model}\label{sec:arma_sim}

We next consider piecewise ARMA$\para{1,1}$ models, with pure AR and MA models as special cases,
\begin{align}
y_t &= c_j + \phi_j y_{t-1} + e_t + \theta_j e_{t-1},
\qquad e_t \overset{i.i.d.}{\sim} \mathcal{N}\para{0,\sigma_j^2},
\end{align}
for $j=1,2,3$, with breakpoints $k_1=100$ and $k_2=200$. For the MA and ARMA models, the \citet{BaiPerron2003} regression omits the moving average terms and relies on the HAC correction for the resulting serial correlation. In all designs, the regime means $c_j/\para{1-\phi_j}$ are approximately $\para{0.2,3.0,0.2}$ and the regime variances $\sigma_j^2\para{1+\theta_j^2+2\phi_j\theta_j}/\para{1-\phi_j^2}$ approximately $\para{1.2,2.0,1.5}$, and the parameters satisfy stationarity and invertibility without near cancellation of the autoregressive and moving average roots. Table~\ref{tab:ARMA_designs} summarizes the designs, and Table~\ref{tab:ARMA_sim_BP} reports results from 2000 Monte Carlo replications with $T=300$.

In the AR designs \textit{a} and \textit{b}, both methods are correctly specified. In design~\textit{a}, the state-space estimates attain a higher state-space likelihood in 34 of the 42 replications where the methods disagree, BIC selects the correct number of breakpoints more often under \citet{BaiPerron2003}, and SEQ equally often under both methods. When the innovation variance also changes, as in design~\textit{b}, the state-space estimates are closer to the true values and selection and coverage are better, for the same reason as in the mean model.

\begin{table}[t]
\centering
\footnotesize
\setlength{\tabcolsep}{4pt}
\renewcommand{\arraystretch}{1.2}
\begin{adjustbox}{max width=\textwidth}
\begin{tabular}{cllcccc}
\toprule
Design & Model & Varying parameters
& $c$ & $\phi$ & $\theta$ & $\sigma$ \\
\midrule
$a$ & AR
& $c$ and $\phi$
& $\para{0.12,0.88,0.08}$
& $\para{0.41,0.71,0.58}$
& $0$
& $1.00$ \\

$b$ & AR
& $c$, $\phi$, and $\sigma$
& $\para{0.05,0.88,0.06}$
& $\para{0.77,0.71,0.68}$
& $0$
& $\para{0.70,1.00,0.90}$ \\

$c$ & MA
& $c$ and $\theta$
& $\para{0.20,3.00,0.20}$
& $0$
& $\para{0.29,0.90,0.60}$
& $1.05$ \\

$d$ & MA
& $c$, $\theta$, and $\sigma$
& $\para{0.20,3.00,0.20}$
& $0$
& $\para{0.20,0.45,0.15}$
& $\para{1.07,1.29,1.21}$ \\

$e$ & ARMA
& $c$ and $\phi$
& $\para{0.14,1.12,0.11}$
& $\para{0.28,0.63,0.47}$
& $0.15$
& $1.00$ \\

$f$ & ARMA
& $c$ and $\theta$
& $\para{0.08,1.20,0.08}$
& $0.60$
& $\para{-0.24,0.20,-0.03}$
& $1.00$ \\

$g$ & ARMA
& $c$, $\phi$, and $\theta$
& $\para{0.14,1.87,0.11}$
& $\para{0.32,0.38,0.44}$
& $\para{0.10,0.55,0.20}$
& $1.00$ \\

$h$ & ARMA
& $c$, $\phi$, $\theta$, and $\sigma$
& $\para{0.05,1.47,0.09}$
& $\para{0.73,0.51,0.56}$
& $\para{0.10,0.35,0.20}$
& $\para{0.70,1.00,0.90}$ \\
\bottomrule
\end{tabular}
\end{adjustbox}
\caption{\footnotesize Parameter configurations for the piecewise AR, MA, and ARMA
designs. Vector entries are ordered by regime, while scalar entries
are common across regimes.}
\label{tab:ARMA_designs}
\end{table}

\begin{sidewaystable}[p]
\centering
\scriptsize
\setlength{\tabcolsep}{1.6pt}
\renewcommand{\arraystretch}{0.7}
\begin{adjustbox}{max width=\linewidth}
\begin{tabular}{c l c c c c c c c c c c c c c c c c c c c c c c c c c c c}
\toprule
 & & \multicolumn{14}{c}{Parameters} & \multicolumn{4}{c}{BIC: $P(\widehat{m}=m)$} & \multicolumn{4}{c}{SEQ: $P(\widehat{m}=m)$} & \multicolumn{1}{c}{DM} & \multicolumn{2}{c}{Coverage} & & \\
\cmidrule(lr){3-16}\cmidrule(lr){17-20}\cmidrule(lr){21-24}\cmidrule(lr){25-25}\cmidrule(lr){26-27}\cmidrule(lr){28-29}
DGP & Method & $k_1$ & $k_2$ & $c_1$ & $c_2$ & $c_3$ & $\phi_1$ & $\phi_2$ & $\phi_3$ & $\theta_1$ & $\theta_2$ & $\theta_3$ & $\sigma_1$ & $\sigma_2$ & $\sigma_3$ & 0 & 1 & 2 & 3 & 0 & 1 & 2 & 3 & Reject & CI 1 & CI 2 & Hit & Imp \\
\midrule
$a$ & True & 100 & 200 & 0.12 & 0.88 & 0.08 & 0.41 & 0.71 & 0.58 & -- & -- & -- & 1.00 & -- & -- &  &  &  &  &  &  &  &  &  &  &  &  &  \\
 & SS & 101.2 & 199.6 & 0.12 & 1.07 & 0.09 & 0.39 & 0.65 & 0.54 & -- & -- & -- & 0.98 & -- & -- & 0.04 & 0.04 & 0.92 & 0.00 & 0.00 & 0.00 & 0.91 & 0.09 & 1.00 & 0.84 & 0.89 & 1958 & 34 \\
 &  & (5.2) & (7.4) & (0.11) & (0.30) & (0.12) & (0.09) & (0.08) & (0.08) & -- & -- & -- & (0.04) & -- & -- &  &  &  &  &  &  &  &  &  & [96.71, 111.80] & [187.51, 207.18] &  &  \\
 & BP & 101.3 & 199.5 & 0.12 & 1.07 & 0.09 & 0.39 & 0.65 & 0.54 &  &  &  & 0.98 & -- & -- & 0.01 & 0.01 & 0.97 & 0.01 & 0.01 & 0.00 & 0.91 & 0.08 & 1.00 & 0.95 & 0.85 &  &  \\
 &  & (5.0) & (6.7) & (0.11) & (0.28) & (0.12) & (0.09) & (0.08) & (0.08) &  &  &  & (0.04) & -- & -- &  &  &  &  &  &  &  &  &  & [88.36, 111.74] & [192.68, 208.33] &  &  \\
\addlinespace[4pt]
$b$ & True & 100 & 200 & 0.05 & 0.88 & 0.06 & 0.77 & 0.71 & 0.68 & -- & -- & -- & 0.70 & 1.00 & 0.90 &  &  &  &  &  &  &  &  &  &  &  &  &  \\
 & SS & 100.7 & 199.8 & 0.05 & 1.06 & 0.07 & 0.73 & 0.65 & 0.63 & -- & -- & -- & 0.69 & 0.98 & 0.88 & 0.07 & 0.08 & 0.83 & 0.02 & 0.00 & 0.03 & 0.89 & 0.07 & 1.00 & 0.89 & 0.87 & 1155 & 823 \\
 &  & (8.4) & (12.1) & (0.09) & (0.32) & (0.12) & (0.08) & (0.09) & (0.09) & -- & -- & -- & (0.05) & (0.08) & (0.07) &  &  &  &  &  &  &  &  &  & [87.53, 106.50] & [189.29, 210.73] &  &  \\
 & BP & 104.4 & 199.2 & 0.05 & 1.13 & 0.07 & 0.74 & 0.63 & 0.63 &  &  &  & 0.70 & 0.97 & 0.89 & 0.27 & 0.05 & 0.67 & 0.01 & 0.16 & 0.09 & 0.67 & 0.07 & 0.98 & 0.80 & 0.86 &  &  \\
 &  & (11.8) & (8.8) & (0.09) & (0.34) & (0.11) & (0.08) & (0.10) & (0.08) &  &  &  & (0.06) & (0.07) & (0.07) &  &  &  &  &  &  &  &  &  & [91.34, 112.44] & [189.55, 211.69] &  &  \\
\addlinespace[4pt]
$c$ & True & 100 & 200 & 0.20 & 3.00 & 0.20 & -- & -- & -- & 0.29 & 0.90 & 0.60 & 1.05 & -- & -- &  &  &  &  &  &  &  &  &  &  &  &  &  \\
 & SS & 100.0 & 200.0 & 0.20 & 3.01 & 0.20 & -- & -- & -- & 0.29 & 0.91 & 0.60 & 1.04 & -- & -- & 0.00 & 0.00 & 1.00 & 0.00 & 0.00 & 0.00 & 0.93 & 0.07 & 1.00 & 0.96 & 0.95 & 930 & 1070 \\
 &  & (1.2) & (1.6) & (0.14) & (0.19) & (0.17) & -- & -- & -- & (0.10) & (0.05) & (0.09) & (0.04) & -- & -- &  &  &  &  &  &  &  &  &  & [97.06, 102.79] & [195.89, 204.00] &  &  \\
 & BP & 100.3 & 199.7 & 0.20 & 3.02 & 0.20 & -- & -- & -- &  &  &  &  &  &  & 0.00 & 0.00 & 0.88 & 0.12 & 0.00 & 0.00 & 0.99 & 0.01 & 1.00 & 0.99 & 0.98 &  &  \\
 &  & (1.9) & (2.1) & (0.14) & (0.20) & (0.17) & -- & -- & -- &  &  &  &  &  &  &  &  &  &  &  &  &  &  &  & [91.36, 104.83] & [194.00, 209.42] &  &  \\
\addlinespace[4pt]
$d$ & True & 100 & 200 & 0.20 & 3.00 & 0.20 & -- & -- & -- & 0.20 & 0.45 & 0.15 & 1.07 & 1.29 & 1.21 &  &  &  &  &  &  &  &  &  &  &  &  &  \\
 & SS & 100.2 & 199.9 & 0.20 & 3.01 & 0.20 & -- & -- & -- & 0.19 & 0.45 & 0.14 & 1.06 & 1.27 & 1.19 & 0.00 & 0.00 & 0.99 & 0.01 & 0.00 & 0.00 & 0.93 & 0.07 & 1.00 & 0.97 & 0.97 & 1406 & 594 \\
 &  & (1.4) & (1.7) & (0.13) & (0.20) & (0.14) & -- & -- & -- & (0.10) & (0.10) & (0.11) & (0.08) & (0.09) & (0.09) &  &  &  &  &  &  &  &  &  & [95.49, 102.79] & [196.93, 204.58] &  &  \\
 & BP & 100.4 & 199.7 & 0.20 & 3.02 & 0.20 & -- & -- & -- &  &  &  &  &  &  & 0.00 & 0.00 & 0.93 & 0.07 & 0.00 & 0.00 & 0.99 & 0.01 & 1.00 & 0.98 & 0.97 &  &  \\
 &  & (1.7) & (1.7) & (0.13) & (0.20) & (0.14) & -- & -- & -- &  &  &  &  &  &  &  &  &  &  &  &  &  &  &  & [93.51, 104.54] & [197.19, 207.57] &  &  \\
\addlinespace[4pt]
$e$ & True & 100 & 200 & 0.14 & 1.12 & 0.11 & 0.28 & 0.63 & 0.47 & 0.15 & -- & -- & 1.00 & -- & -- &  &  &  &  &  &  &  &  &  &  &  &  &  \\
 & SS & 100.9 & 199.7 & 0.15 & 1.35 & 0.12 & 0.23 & 0.56 & 0.41 & 0.19 & -- & -- & 0.98 & -- & -- & 0.02 & 0.01 & 0.97 & 0.00 & 0.00 & 0.00 & 0.94 & 0.06 & 1.00 & 0.86 & 0.91 & 1336 & 662 \\
 &  & (3.9) & (5.0) & (0.13) & (0.34) & (0.14) & (0.13) & (0.10) & (0.11) & (0.10) & -- & -- & (0.04) & -- & -- &  &  &  &  &  &  &  &  &  & [97.04, 110.18] & [189.20, 206.26] &  &  \\
 & BP & 100.7 & 199.1 & 0.12 & 1.05 & 0.09 & 0.39 & 0.66 & 0.54 &  &  &  &  &  &  & 0.01 & 0.01 & 0.98 & 0.00 & 0.01 & 0.01 & 0.94 & 0.05 & 1.00 & 0.97 & 0.92 &  &  \\
 &  & (4.1) & (5.3) & (0.10) & (0.24) & (0.11) & (0.09) & (0.07) & (0.08) &  &  &  &  &  &  &  &  &  &  &  &  &  &  &  & [85.74, 111.33] & [191.60, 209.12] &  &  \\
\addlinespace[4pt]
$f$ & True & 100 & 200 & 0.08 & 1.20 & 0.08 & 0.60 & -- & -- & -0.24 & 0.20 & -0.03 & 1.00 & -- & -- &  &  &  &  &  &  &  &  &  &  &  &  &  \\
 & SS & 100.5 & 199.7 & 0.09 & 1.40 & 0.09 & 0.54 & -- & -- & -0.20 & 0.24 & 0.01 & 0.98 & -- & -- & 0.05 & 0.01 & 0.93 & 0.01 & 0.00 & 0.03 & 0.87 & 0.11 & 1.00 & 0.91 & 0.90 & 1228 & 766 \\
 &  & (5.1) & (6.8) & (0.09) & (0.30) & (0.12) & (0.09) & -- & -- & (0.15) & (0.13) & (0.14) & (0.04) & -- & -- &  &  &  &  &  &  &  &  &  & [91.96, 104.93] & [192.55, 209.64] &  &  \\
 & BP & 101.5 & 199.4 & 0.09 & 1.39 & 0.09 & 0.55 & -- & -- &  &  &  &  &  &  & 0.00 & 0.00 & 0.96 & 0.04 & 0.11 & 0.00 & 0.86 & 0.03 & 1.00 & 0.93 & 0.92 &  &  \\
 &  & (5.7) & (5.5) & (0.09) & (0.20) & (0.11) & (0.05) & -- & -- &  &  &  &  &  &  &  &  &  &  &  &  &  &  &  & [89.22, 107.90] & [192.60, 212.49] &  &  \\
\addlinespace[4pt]
$g$ & True & 100 & 200 & 0.14 & 1.87 & 0.11 & 0.32 & 0.38 & 0.44 & 0.10 & 0.55 & 0.20 & 1.00 & -- & -- &  &  &  &  &  &  &  &  &  &  &  &  &  \\
 & SS & 100.4 & 199.9 & 0.14 & 2.00 & 0.12 & 0.29 & 0.34 & 0.38 & 0.13 & 0.57 & 0.24 & 0.98 & -- & -- & 0.00 & 0.00 & 0.99 & 0.01 & 0.00 & 0.00 & 0.95 & 0.05 & 1.00 & 0.92 & 0.91 & 930 & 1070 \\
 &  & (2.8) & (4.2) & (0.12) & (0.39) & (0.14) & (0.20) & (0.12) & (0.15) & (0.23) & (0.12) & (0.17) & (0.04) & -- & -- &  &  &  &  &  &  &  &  &  & [94.61, 104.61] & [194.58, 207.73] &  &  \\
 & BP & 99.8 & 199.2 & 0.11 & 1.18 & 0.08 & 0.39 & 0.62 & 0.54 &  &  &  &  &  &  & 0.00 & 0.00 & 0.99 & 0.00 & 0.01 & 0.01 & 0.94 & 0.04 & 1.00 & 0.98 & 0.95 &  &  \\
 &  & (3.1) & (4.3) & (0.10) & (0.22) & (0.10) & (0.09) & (0.06) & (0.08) &  &  &  &  &  &  &  &  &  &  &  &  &  &  &  & [80.82, 108.24] & [191.85, 213.97] &  &  \\
\addlinespace[4pt]
$h$ & True & 100 & 200 & 0.05 & 1.47 & 0.09 & 0.73 & 0.51 & 0.56 & 0.10 & 0.35 & 0.20 & 0.70 & 1.00 & 0.90 &  &  &  &  &  &  &  &  &  &  &  &  &  \\
 & SS & 100.5 & 199.5 & 0.06 & 1.67 & 0.09 & 0.68 & 0.45 & 0.50 & 0.13 & 0.39 & 0.25 & 0.69 & 0.97 & 0.88 & 0.01 & 0.01 & 0.94 & 0.04 & 0.00 & 0.01 & 0.90 & 0.09 & 1.00 & 0.90 & 0.89 & 842 & 1149 \\
 &  & (6.2) & (9.2) & (0.10) & (0.44) & (0.13) & (0.11) & (0.13) & (0.13) & (0.14) & (0.15) & (0.15) & (0.05) & (0.08) & (0.07) &  &  &  &  &  &  &  &  &  & [87.24, 103.89] & [192.82, 209.80] &  &  \\
 & BP & 101.9 & 198.7 & 0.05 & 1.13 & 0.06 & 0.74 & 0.64 & 0.63 &  &  &  &  &  &  & 0.25 & 0.03 & 0.72 & 0.00 & 0.23 & 0.10 & 0.64 & 0.03 & 0.95 & 0.90 & 0.95 &  &  \\
 &  & (8.1) & (6.0) & (0.08) & (0.25) & (0.09) & (0.07) & (0.07) & (0.07) &  &  &  &  &  &  &  &  &  &  &  &  &  &  &  & [83.97, 110.06] & [187.73, 216.37] &  &  \\
\bottomrule
\end{tabular}
\end{adjustbox}
\vspace{-0.1cm}
\caption{\footnotesize Finite sample results for the piecewise AR(1), MA(1), and ARMA(1,1) designs from 2000 Monte Carlo replications, comparing the state-space breakpoint estimator (SS) and the \cite{BaiPerron2003} estimator (BP). Reported are mean parameter estimates with standard deviations in parentheses, BIC and SEQ selection frequencies, the double-maximum test (DM) rejection rate, coverage of the 95\% confidence intervals for the break dates with bracketed average bounds, ``Hit" counting replications where SS and BP agree on the break dates, and ``Imp" counting those where the SS breakpoints yield a higher state-space log-likelihood than the BP breakpoints. A dash marks a parameter that the method is able to estimate but that is absent from the design or held constant across regimes, and an empty cell marks a parameter that the method cannot estimate. Parameters held constant across regimes are reported once, in the first regime column.}
\label{tab:ARMA_sim_BP}
\end{sidewaystable}

In the MA designs \textit{c} and \textit{d}, the regression contains no lagged dependent variable, so the moving average dynamics can be left in the disturbances as recommended by \citet{BaiPerron2003}. In both designs, the state-space estimates attain a higher state-space likelihood in every replication where the methods disagree. In design~\textit{c}, the state-space estimates are less dispersed, while the \citet{BaiPerron2003} intervals have higher coverage but are about twice as wide. In design~\textit{d}, where the innovation variance also changes, the state-space BIC selects two breakpoints more often and its intervals are about a third narrower at similar coverage.

In the ARMA designs \textit{e} to \textit{h}, the lagged regressor is correlated with the composite error of the regression, so the least-squares coefficients do not estimate the ARMA parameters. In design~\textit{g}, for example, the regression gives a middle-regime persistence of 0.62 against a true value of 0.38. The state-space estimator recovers all ARMA parameters, including the moving average coefficients and regime-specific variances, with modest finite-sample bias. Where the methods disagree on the break dates, the state-space breakpoints attain a higher state-space likelihood in at least 99\% of the replications, so the iterative search performs well. SEQ selects the correct number of breakpoints at least as often under the state-space estimator in all four designs. Under BIC, the state-space estimator selects the correct number markedly more often in design~\textit{h}, where the innovation variance also changes, and slightly less often in designs~\textit{e} and~\textit{f}. The state-space intervals are narrower for every breakpoint, in most cases substantially. Their coverage lies between $0.86$ and $0.92$, against $0.90$ to $0.98$ for \citet{BaiPerron2003}. As is common for intervals based on shrinking-break asymptotics, coverage is somewhat below the nominal level in finite samples, most notably when the regime after a break is persistent. The likelihood-ratio-based confidence sets of \citet{EoMorley2015} offer a natural extension to the state-space setting.

Overall, breakpoint detection depends on the magnitude of the changes in the underlying parameters and not only on changes in the unconditional mean and variance. The state-space estimator treats the MA and ARMA models correctly, while the \citet{BaiPerron2003} estimator provides a regression benchmark that remains valid where its conditions hold. In the designs without breakpoints, reported in Table~\ref{S-tab:size_nobreak} of the Supplement, the state-space BIC selects no breakpoints in more than $99\%$ of the replications in the mean designs and in at least $97\%$ in the ARMA designs. The state-space double-maximum test rejects in $5\%$ and $7\%$ of the replications in the two mean designs, against $11\%$ and $10\%$ for \citet{BaiPerron2003}. In the ARMA designs, its rejection rate is between $5\%$ and $9\%$ in designs~\textit{a}, \textit{c}, and~\textit{e}, and between $10\%$ and $19\%$ in the other designs, most of which allow three or four parameters to change. Our SEQ selection starts with this test and therefore has the same false detection rate. The \citet{BaiPerron2003} double-maximum test exceeds the nominal level in seven of the eight designs, with rates up to $27\%$. The state-space double-maximum test is thus closer to its nominal size than the \citet{BaiPerron2003} test in both mean designs and six of the eight ARMA designs, and the state-space BIC rarely selects spurious breakpoints.

\section{Empirical application}
\label{Application}

In Section~\ref{S-subsec:real_rate_application} of the Supplement we validate the procedure on the U.S.\ \textit{ex post} real interest rate, a standard benchmark analyzed by \citet{GarciaPerron1996} and \citet{BaiPerron2003}, where the state-space and regression procedures locate the same breakpoints.
 
The main application studies breakpoints in the mixed-frequency dynamic factor model of U.S.\ economic activity proposed by \citet{mariano2003}, adapting \citet{stock1989} to combine quarterly and monthly indicators through a common latent monthly factor. Its latent dynamics, mixed frequencies, and missing observations fall outside the standard regression framework for breakpoint detection. Related models are used to assess economic conditions \citep{arubadiebold2009} and develop forecasting systems \citep{schorfheide2015}.
 
We retain the specification of \citet{mariano2003} but allow the persistence and innovation variance of the common factor to change at unknown dates. Holding these parameters constant pools periods with shocks that differ in magnitude and persistence and can obscure changes in aggregate dynamics. The factor loadings and idiosyncratic dynamics remain constant across regimes, yielding a partial-break model in the sense of Section~\ref{sec:partial_break_model}.
 
The five seasonally adjusted indicators are obtained from FRED. The quarterly indicator is real gross domestic product (GDP, GDPC1) \citep{bea_gdpc1}. The monthly indicators are nonfarm payroll employment (EMP, PAYEMS) \citep{fred_payems}, real personal income excluding current transfer receipts (INC, W875RX1) \citep{fred_w875rx1}, industrial production (IIP, INDPRO) \citep{fred_indpro}, and real manufacturing and trade industries sales (SLS, CMRMTSPL) \citep{fred_cmrmtspl}.
 
Following \citet{mariano2003}, growth rates are calculated as log differences multiplied by 100 and demeaned before estimation. The series are not standardized, and the model contains no intercepts. Our short sample runs from February 1967, the first month with sales growth available from FRED, through December 2000. It therefore begins later than that of \citet{mariano2003} but retains the same endpoint. We also consider a longer sample extending through June 2026, with the same starting date.

Let \(d_{1,t}\) denote quarterly GDP growth and \(d_{n,t}\), for \(n=2,\ldots,N\), the four monthly growth series, where \(N=5\). Following \citet{mariano2003}, the monthly measurement equations are
\begin{align}
d_{n,t} &= \beta_n f_t + u_{n,t},
\qquad n=2,\ldots,N,
\label{mm_monthly}
\end{align}
where \(f_t\) is the common monthly factor and \(u_{n,t}\) is the idiosyncratic component. Quarterly GDP growth satisfies
\begin{equation}
\begin{split}
d_{1,t} &= \frac{1}{3}\para{f_t+u_{1,t}}
         + \frac{2}{3}\para{f_{t-1}+u_{1,t-1}}
         + \para{f_{t-2}+u_{1,t-2}}\\
         &\quad + \frac{2}{3}\para{f_{t-3}+u_{1,t-3}}
         + \frac{1}{3}\para{f_{t-4}+u_{1,t-4}}.
\end{split}
\label{mm_gdp_aggregation}
\end{equation}
The weights follow from approximating the quarterly level of GDP by the geometric mean of its three latent monthly levels, so that quarterly GDP growth is a linear combination of latent monthly growth rates. GDP growth is observed only in the third month of each quarter, and the Kalman filter uses only the series observed in each month. The asymptotic results require Assumption~\ref{ass:regime_mle} to hold for the likelihood of the observed data. The GDP loading is normalized to one, which fixes the scale of the factor.

Within regime \(j\), the common factor follows
\begin{align}
f_t &= \phi_{f,j} f_{t-1} + v_{f,t},
\qquad v_{f,t}\sim\mathcal{N}\para{0,\sigma_{f,j}^2},
\label{mm_common_factor}
\end{align}
for \(t\in\{k_{j-1}+1,\ldots,k_j\}\) and \(j=1,\ldots,m+1\). Each idiosyncratic component follows
\begin{align}
u_{n,t} &= \phi_{u,n,1}u_{n,t-1} + \phi_{u,n,2}u_{n,t-2}
        + v_{u,n,t},
\qquad v_{u,n,t}\sim\mathcal{N}\para{0,\sigma_{u,n}^2}.
\label{mm_specific_factor}
\end{align}
The autoregressive orders are those selected by \citet{mariano2003}. The disturbances are serially and mutually independent, so the common factor captures all common variation. Only \(\phi_{f,j}\) and \(\sigma_{f,j}^2\) change across regimes.
 
In a simulation study of a smaller version of the model with two breaks in the factor dynamics, reported in Section~\ref{S-sec:supp_dfm} of the Supplement, BIC selects the two breakpoints in more than 99\% of the replications and SEQ in 96\%. The estimated breakpoints lie within a few months of the true dates, and the confidence intervals cover them in 84\% and 86\% of the replications, below the nominal level as in the ARMA designs.
 
\begin{table}[t]
\centering
{
\fontsize{8.5}{10}\selectfont
\setlength{\tabcolsep}{1pt}
\renewcommand{\arraystretch}{1.15}
\setlength{\abovetopsep}{0pt}
\setlength{\aboverulesep}{0pt}
\setlength{\belowrulesep}{0pt}
\setlength{\belowbottomsep}{0pt}
\begin{tabular*}{\textwidth}{
@{\extracolsep{\fill}}ccccc
@{\hspace{6pt}\vrule width 0.4pt\hspace{6pt}}
lcccc@{}}
\toprule
\multicolumn{5}{l@{\hspace{6pt}\vrule width 0.4pt\hspace{6pt}}}{%
\rule[-1.1ex]{0pt}{3.4ex}\textit{Panel A. Regime-specific common factor parameters}}
&
\multicolumn{5}{l}{%
\rule[-1.1ex]{0pt}{3.4ex}\textit{Panel B. Invariant parameters}}
\\
\midrule
Regime $j$ & $\phi_{f,j}$ & $\sigma_{f,j}$ & Breakpoint & 95\% CI
& Series & $\phi_{u,1}$ & $\phi_{u,2}$ & $\sigma_u$ & $\beta$ \\
\midrule
\multicolumn{10}{l}{\rule[-0.8ex]{0pt}{3ex}\textit{Short sample, February 1967 to December 2000}} \\ \hline
1 & 0.5334 & 0.3366 & 1983-12 & [1981-10, 1984-12]
& $\Delta\log(\mathrm{GDP})$ & 0.6372 & -0.5528 & 0.2391 & 1 (fixed) \\
  & (0.0685) & (0.0301) & & &
  & (0.3306) & (0.0987) & (0.0830) & \\[1pt]
2 & 0.7899 & 0.0802 & &
& $\Delta\log(\mathrm{EMP})$ & 0.1624 & 0.5220 & 0.1033 & 0.5243 \\
  & (0.0655) & (0.0139) & & &
  & (0.0484) & (0.0530) & (0.0058) & (0.0438) \\[1pt]
  & & & & &
  $\Delta\log(\mathrm{INC})$ & -0.2389 & -0.0492 & 0.4533 & 0.7167 \\
  & & & & &
  & (0.0510) & (0.0508) & (0.0162) & (0.0802) \\[1pt]
  & & & & &
  $\Delta\log(\mathrm{IIP})$ & -0.2628 & -0.1319 & 0.4165 & 2.1071 \\
  & & & & &
  & (0.0806) & (0.0735) & (0.0238) & (0.1457) \\[1pt]
  & & & & &
  $\Delta\log(\mathrm{SLS})$ & -0.4024 & -0.1761 & 0.7796 & 1.8810 \\
  & & & & &
  & (0.0527) & (0.0517) & (0.0297) & (0.1499) \\
\midrule
\multicolumn{10}{l}{\rule[-0.8ex]{0pt}{3ex}\textit{Long sample, February 1967 to June 2026}} \\ \hline
1 & 0.6941 & 0.1964 & 1983-10 & [1982-06, 1985-10]
& $\Delta\log(\mathrm{GDP})$ & -1.4193 & -0.7779 & 0.8017 & 1 (fixed) \\
  & (0.0602) & (0.0139) & & &
  & (0.0685) & (0.0639) & (0.0583) & \\[1pt]
2 & 0.9467 & 0.0535 & 2010-05 & [2010-04, 2011-12]
& $\Delta\log(\mathrm{EMP})$ & 0.3540 & 0.4784 & 0.0774 & 1.2004 \\
  & (0.0198) & (0.0055) & & &
  & (0.0521) & (0.0535) & (0.0055) & (0.0516) \\[1pt]
3 & -0.1513 & 0.0077 & 2020-02 & [2019-12, 2021-03]
& $\Delta\log(\mathrm{INC})$ & -0.1451 & -0.0608 & 0.5373 & 0.6717 \\
  & (0.1623) & (0.0288) & & &
  & (0.0384) & (0.0379) & (0.0143) & (0.0484) \\[1pt]
4 & -0.0007 & 2.5966 & 2022-02 & [2021-10, 2022-05]
& $\Delta\log(\mathrm{IIP})$ & -0.0016 & 0.0740 & 0.6300 & 1.4040 \\
  & (0.2043) & (0.3908) & & &
  & (0.0429) & (0.0389) & (0.0172) & (0.0785) \\[1pt]
5 & 0.0423 & 0.0329 & &
& $\Delta\log(\mathrm{SLS})$ & -0.1997 & -0.0357 & 0.8931 & 1.3504 \\
  & (0.2073) & (0.0115) & & &
  & (0.0389) & (0.0385) & (0.0242) & (0.0842) \\
\bottomrule
\end{tabular*}
}
\vspace{-0.2cm}
\caption{\footnotesize
\citet{mariano2003} dynamic factor model with regime-dependent common
factor persistence and innovation standard deviation estimated over the short
and the long sample. Standard errors are reported in parentheses. Panel A reports
the regime-specific parameters, estimated breakpoints, and 95\% confidence intervals based on shrinking-break asymptotics. Panel B reports the invariant
parameters. In the short sample, at most four breakpoints are considered, and BIC and SEQ both select one break. In the long sample, at most eight breakpoints are considered, BIC selects four breaks and SEQ selects six. In both samples the double-maximum test rejects the null of no breaks at the 5\% level.}
\label{tab:mm_dynamic_factor_full_short_m2}
\label{tab:mm_dynamic_factor_full_long_m6}
\end{table}

Panel A of Table~\ref{tab:mm_dynamic_factor_full_short_m2} reports the short sample results, allowing up to four breakpoints and a minimum regime length of 18 months. BIC and the sequential procedure select one break, and the double-maximum test rejects the null of no breaks. The critical values of the double-maximum and sequential tests use $p_{\theta}=2$, the number of parameters that change across regimes. The December 1983 estimate is close to the onset of the Great Moderation documented by \citet{stockwatson2002}, with a confidence interval from October 1981 to December 1984.
 
Persistence rises from 0.53 to 0.79, while the innovation standard deviation falls from 0.34 to 0.08, reducing the unconditional variation of the factor. Aggregate fluctuations after December 1983 are therefore smaller and more persistent. The constant-parameter estimates of \citet{mariano2003} are close to our estimates before December 1983 but markedly different from those after. The broadly similar factor loadings indicate that the partial-break specification retains the central measurement pattern of the original model.
 
\begin{figure}[t]
    \centering
    \begin{subfigure}{\linewidth}
        \centering
        \includegraphics[width=0.7\linewidth]{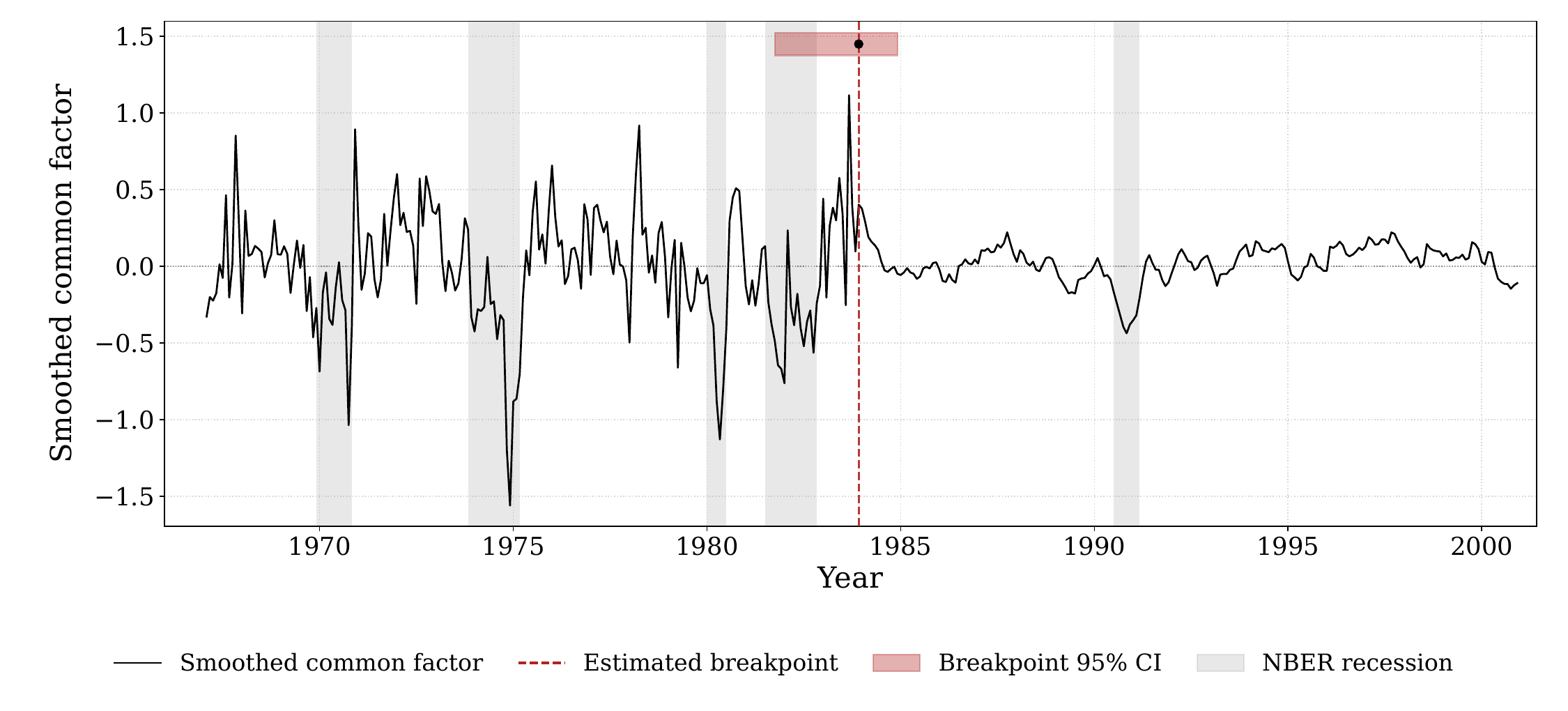}
        \vspace{-0.2cm}
        \caption{\footnotesize Short sample}
        \label{fig:mm_factor_short}
    \end{subfigure}
    \begin{subfigure}{\linewidth}
        \centering
        \includegraphics[width=0.7\linewidth]{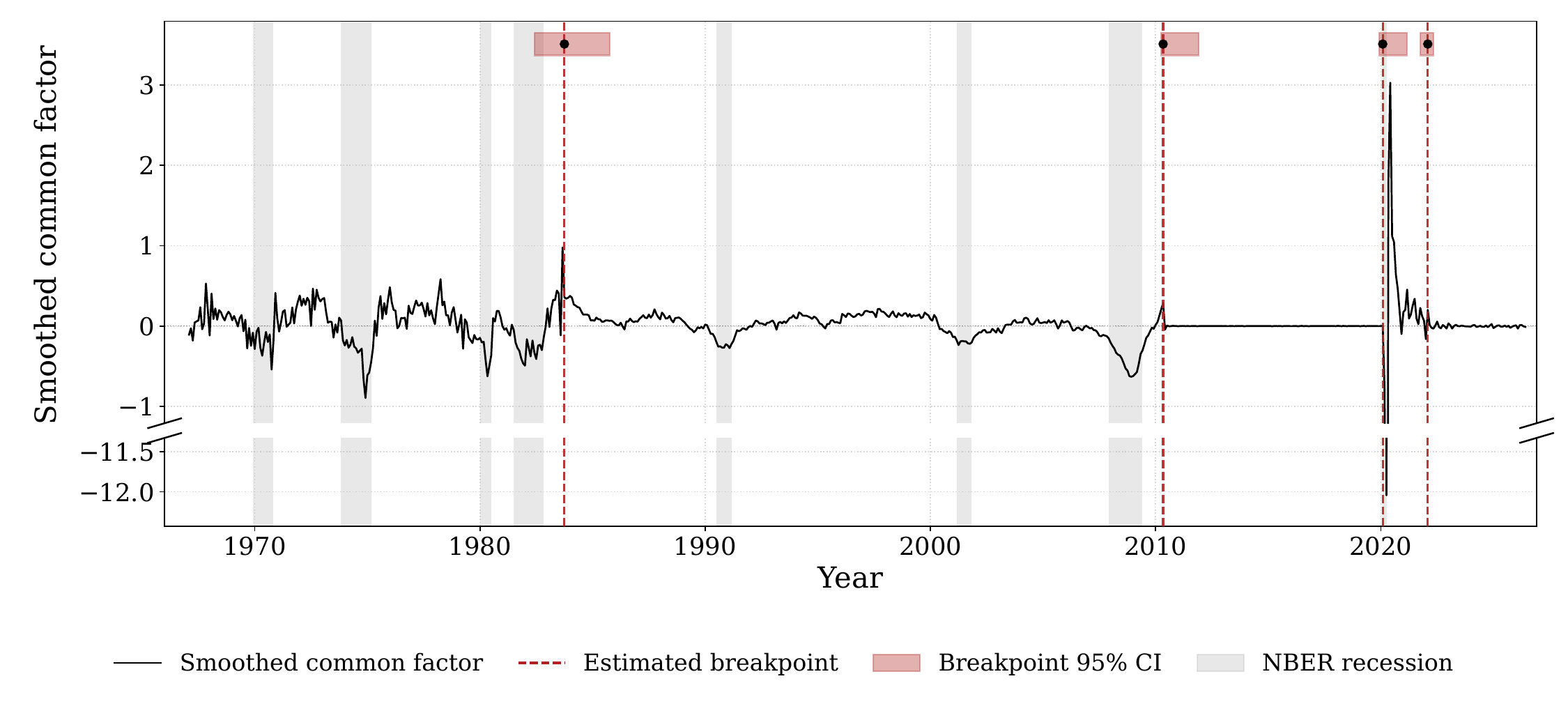}
        \vspace{-0.2cm}
        \caption{\footnotesize Long sample}
        \label{fig:mm_factor_long}
    \end{subfigure}
    \vspace{-0.3cm}
    \caption{\footnotesize Smoothed common factor from the dynamic factor model with breaks in the common factor dynamics, estimated on the short sample (a) and the long sample (b). In panel (b), a broken vertical axis prevents the COVID-19 trough from compressing the historical variation. Red dashed vertical lines and black dots mark the estimated breakpoints and red bands the 95\% confidence intervals. Gray bands mark U.S. recessions dated by the NBER \citep{nber_recessions}.}
    \label{fig:mm_factor}
\end{figure}

Figure~\ref{fig:mm_factor_short} shows the reduction in the variation of the smoothed factor, \(\hat f_{t|T}=\mathbb{E}[f_t\mid\mathcal{F}_T]\). As in \citet{mariano2003}, a coincident index can be constructed by cumulating the smoothed factor with mean monthly GDP growth.

Panel B of Table~\ref{tab:mm_dynamic_factor_full_long_m6} reports the long sample results through June 2026, with up to eight breakpoints and a minimum regime length of 24 months. BIC selects four breaks and the sequential procedure six, and the double-maximum test rejects the null of no breaks. We report the BIC specification, since BIC was the more reliable selection rule in the simulations of Section~\ref{sec:arma_sim}. The October 1983 estimate is close to the short sample estimate. The May 2010 break marks the end of the period that includes the financial crisis, and the February 2020 and February 2022 breaks delimit the pandemic regime. This regime has the minimum allowed length, so the theory does not guarantee 95\% coverage for the intervals around its start and end dates.
 
The parameter estimates distinguish these episodes. Between October 1983 and May 2010, persistence is high and innovation variance is low, so the financial crisis does not form a separate regime. Between May 2010 and February 2020, the innovation standard deviation is close to zero and estimated persistence is slightly negative. In the pandemic regime the innovation standard deviation rises to 2.60 while persistence remains essentially zero. After February 2022, the factor combines low variance with low persistence rather than returning to the dynamics before 2010. Figure~\ref{fig:mm_factor_long} illustrates these changes in the smoothed factor.
 
Related studies allow factor loadings to break in large-dimensional models estimated by principal components \citep{BreitungEickmeier2011,BaiDuanHan2023,BaiDuanHan2024}, or let the factor mean switch between recurrent regimes while persistence and innovation variance remain fixed \citep{kimnelson1998}. Our specification holds the number of series fixed and allows permanent changes in factor persistence and innovation variance, with confidence intervals for the break dates. Since loading changes can be observationally equivalent to changes in factor variance \citep{BaiDuanHan2024},  this interpretation is conditional on the constant-loading restriction and GDP normalization.

\section{Conclusion}
\label{Conclusion}
In this paper, we develop maximum likelihood estimation of multiple breakpoints in linear Gaussian state-space models. This extends breakpoint analysis beyond regression-based settings to models with latent states, moving average components, measurement error, and missing observations. The main technical step is to control how the filtered state carried across a candidate breakpoint affects the likelihood, which allows the arguments of \citet{Bai2000} to be extended.
The resulting theory gives oracle-equivalent parameter estimators, feasible confidence intervals under shrinking breaks with observed and latent states, a consistent information criterion for the number of breaks, and likelihood-ratio tests with known asymptotic null distributions.

Simulations show performance comparable to regression-based methods in benchmark settings and gains in breakpoint precision when innovation variances change. An application to a mixed-frequency dynamic factor model identifies breaks in common factor dynamics associated with the Great Moderation and the COVID-19 pandemic. Extensions to non-stationary states, diffuse initialization, and within-regime heteroskedasticity remain for future research.

\appendix

\section{Preliminary results}
\label{Appendix_preliminary}
\subsection{Notational introduction}
\label{sec:notation}

Let $k=\left(k_1,\ldots,k_m\right)$ and $k^0=\left(k_1^0,\ldots,k_m^0\right)$. Throughout the appendix, integer segment endpoints $0\leq a<b\leq T$ correspond to the observation subset $\left\{a+1,\ldots,b\right\}$.

The likelihood \(L_T\left(k,\gamma\right)\) maximized by the estimator is evaluated by a single Kalman filter recursion over \(t=1,\ldots,T\). At every candidate breakpoint \(k_i\), the filter enters the next segment with the filtered state \(\hat{\alpha}_{k_i\mid k_i}\) and only the regime-specific system matrices are switched, so the filter is not restarted. We refer to \(L_T\left(k,\gamma\right)\) as the operational likelihood. The full-sample likelihood ratio and its profile version are $\Lambda_T(k,\gamma) = L_T(k,\gamma) / L_T(k^0,\gamma^0)$ and $\Lambda_T(k) = \sup_{\gamma\in\Gamma^{m+1}} \Lambda_T(k,\gamma)$.

For the theoretical arguments, it is convenient to work with an auxiliary likelihood in which the Kalman filter is restarted at segment boundaries. For \(\gamma\in\Gamma\), the restarted-segment likelihood is
\begin{align}
L_{\mathrm{seg}}\left(a,b;\gamma\right)
&=
\prod_{t=a+1}^{b}
f_{a,t}^{\mathrm{seg}}
\left(
y_t
\mid
\mathcal F_{a+1:t-1};
\gamma
\right),
\nonumber
\end{align}
where \(f_{a,t}^{\mathrm{seg}}\) is the one-step-ahead prediction density of a Kalman filter restarted immediately before observation \(a+1\) with the initialization implied by \(\gamma\), and $\mathcal F_{a+1:t-1}
=
\sigma\left(y_{a+1},\ldots,y_{t-1}\right)$. The restarted-segment likelihood is used only as a theoretical device. Lemma~\ref{lem:likelihood_ratio_splitting} connects it to the operational likelihood using the state-forgetting property of the Kalman filter. 

If $\{a+1,\ldots,b\}\subseteq\{k_{i-1}^0+1,\ldots,k_i^0\}$, define the segment likelihood ratio and its profile version by $D(a,b;\gamma) = L_{\mathrm{seg}}(a,b;\gamma) / L_{\mathrm{seg}}(a,b;\gamma_i^0)$ and $D(a,b) = \sup_{\gamma\in\Gamma} D(a,b;\gamma)$.
If \(\left\{a+1,\ldots,b\right\}\) overlaps more than one true regime, \(D\left(a,b;\gamma\right)\) is the product of the segment likelihood ratios over the parts of \(\left\{a+1,\ldots,b\right\}\) induced by the true breakpoints, with the same candidate \(\gamma\) on every part and the true regime parameter in each denominator, and \(D\left(a,b\right)\) is defined as before.
To simplify notation, we suppress the regressors in the proofs. When regressors are present, every bound stated in terms of $\left\|y_t\right\|$ holds with $\left\|y_t\right\|$ replaced by $\left\|y_t\right\|+\left\|x_t\right\|$.

For the local likelihood arguments, it is useful to introduce a centered segment likelihood ratio, following \citet{BaiLumsdaineStock1998}, \citet{Bai2000}, and \citet{QuPerron2007}. For \(\left\{a+1,\ldots,b\right\}\subseteq\left\{k_{i-1}^0+1,\ldots,k_i^0\right\}\) and any \(\gamma^*\in\mathbb R^p\) with $\gamma_i^0+T^{-1/2}\gamma^*\in\Gamma$,
define $\mathcal L\left(a,b;\gamma^*\right)
=
D\left(
a,b;
\gamma_i^0+T^{-1/2}\gamma^*
\right).$ Since the mapping
\(\gamma\mapsto\gamma^*=\sqrt{T}\left(\gamma-\gamma_i^0\right)\)
is one-to-one,
\begin{align}
D\left(a,b\right)
&=
\sup_{\substack{
\gamma^*\in\mathbb R^p\\
\gamma_i^0+T^{-1/2}\gamma^*\in\Gamma
}}
\mathcal L\left(a,b;\gamma^*\right).
\nonumber
\intertext{If \(\left\{a+1,\ldots,b\right\}\) overlaps regimes \(i\) and \(i+1\), with $k_i^0\in
\left\{a+1,\ldots,b-1\right\}$, the product definition of \(D\) gives}
D\left(a,b;\gamma\right)
&=
\mathcal L\left(
a,k_i^0;
\sqrt{T}\left(\gamma-\gamma_i^0\right)
\right)
\mathcal L\left(
k_i^0,b;
\sqrt{T}\left(\gamma-\gamma_{i+1}^0\right)
\right).
\nonumber
\end{align}

\subsection{Likelihood decomposition}
\label{sec:app_innovations_score}

Lemma~\ref{lem:likelihood_ratio_splitting} shows that the operational and the restarted log-likelihood ratios differ uniformly by at most $O_p\left(\log T\right)$, so that global likelihood comparisons can be made segment by segment. Lemma~\ref{lem:carried_tail} shows that, under shrinking breaks, moving one breakpoint changes the log-likelihood only through the reassigned observations, up to a negligible term.

\begin{lemma}[Likelihood ratio splitting]
\label{lem:likelihood_ratio_splitting}
Suppose Assumptions~\ref{A1_bai}--\ref{ass:regime_mle} hold.
Fix $\rho\in(0,1)$ and define $\mathcal R_T(k)=\log\Lambda_T(k)
       -\sum_{j=1}^{m+1}\log D(k_{j-1},k_j)$ for any partition $k$.
Then
\begin{align}
 \sup_{k\in\mathcal K_\rho}|\mathcal R_T(k)|
   &=O_p(\log T),\label{eq:split_remainder_global}\\
 \mathcal R_T(k^0)&=O_p(1).
 \label{eq:split_remainder_true}
\end{align}
\end{lemma}

\begin{proof}
Throughout the proof, $C<\infty$ and $\phi\in\left(0,1\right)$ denote constants that are uniform over all filters considered, including the restarted filters, since each starts from a stationary initialization and has at most a fixed number of parameter changes, as covered by Assumption~\ref{ass:regime_mle:i}.
    For $k\in\mathcal K_\rho$ and
$\gamma=\left(\gamma_1,\ldots,\gamma_{m+1}\right)\in\Gamma^{m+1}$ define
$\Lambda_T^{\mathrm{seg}}\left(k,\gamma\right)
=\prod_{j=1}^{m+1}D\left(k_{j-1},k_j;\gamma_j\right)$.
Since the factors depend on separate components of $\gamma$,
$\Lambda_T^{\mathrm{seg}}\left(k\right)
=\sup_{\gamma\in\Gamma^{m+1}}\Lambda_T^{\mathrm{seg}}\left(k,\gamma\right)
=\prod_{j=1}^{m+1}D\left(k_{j-1},k_j\right)$,
so that $\mathcal R_T\left(k\right)
=\log\Lambda_T\left(k\right)-\log\Lambda_T^{\mathrm{seg}}\left(k\right)$.

In $\Lambda_T\left(k,\gamma\right)$ the numerator filter is carried
across the candidate breakpoints and the denominator filter across
the true breakpoints. In $\Lambda_T^{\mathrm{seg}}\left(k,\gamma\right)$, by the definition of $D$ for a segment overlapping several true regimes, both the numerator and the denominator filters are restarted at every candidate and every true breakpoint. Replacing the restarts one at a
time and telescoping, the two log ratios therefore differ by a sum of
at most $4m$ single-restart effects, each of which compares a filter
continued through a point $a$ with the same filter restarted at $a$.

Consider one such restart at $a$, and let $b$ denote the next restart common to both filters, or $b=T$ if there is none. After $b$ the two filters coincide. For $q\in\left\{\mathrm c,\mathrm r\right\}$, let $\hat{\alpha}_{t\mid t-1}^q$ and $P_{t\mid t-1}^q$ denote the predicted state mean and covariance of the filter continued through $a$ ($q=\mathrm c$) and of the same filter restarted at $a$ with the initialization of the restarted segment likelihood ($q=\mathrm r$). For $a<t\leq b$ both filters use the same observations and system matrices, and the transition into $t+1$ uses $A_{t+1}$ as in Equation~\eqref{SS}. Write $F_t^q=Z_tP_{t\mid t-1}^qZ_t^\prime+H_t$ and $K_t^q=A_{t+1}P_{t\mid t-1}^qZ_t^\prime\left(F_t^q\right)^{-1}$ for the prediction-error covariance and the Kalman gain, and $L_t^q=A_{t+1}-K_t^qZ_t$. Only $F_t^q$ is inverted, so $H_t$ and $Q_t$ may be singular. The Kalman gains $K_t^q$ and the predictions $\hat\alpha_{t+1\mid t}^q$ and $P_{t+1\mid t}^q$ are used only for $a<t<b$, whereas $F_t^q$ and the log-likelihood contributions are defined for $a<t\leq b$.

Under the model used by each filter, $P_{t\mid t-1}^q$ is the conditional covariance of $\alpha_t$ given past observations. It is therefore no larger than the unconditional covariance of $\alpha_t$, which is uniformly bounded because $A$ is stable on $\Theta$, the filter starts from a stationary distribution, and the system matrices change at most $m$ times. By Assumption~\ref{ass:regime_mle:i}, $F_t^q$ is uniformly positive definite and $\left\|L_{t-1}^q\cdots L_s^q\right\|\leq C\phi^{t-s}$ for $a<s<t\leq b$. Subtracting the two Kalman covariance updates and using
the matrix inverse identity gives
$$P_{t+1\mid t}^{\mathrm c}-P_{t+1\mid t}^{\mathrm r}
=L_t^{\mathrm c}\left(P_{t\mid t-1}^{\mathrm c}-P_{t\mid t-1}^{\mathrm r}\right)L_t^{\mathrm r \prime},$$
and uniform positive definiteness of $F_t^q$ transfers the resulting bound to the gain. Hence, for some finite $C$ and $\phi\in\left(0,1\right)$,
\begin{align}
\left\|P_{a+h\mid a+h-1}^{\mathrm c}-P_{a+h\mid a+h-1}^{\mathrm r}\right\|
\leq C\phi^h,
\qquad
\left\|K_{a+h}^{\mathrm c}-K_{a+h}^{\mathrm r}\right\|
\leq C\phi^h,
\label{eq:restart_filter_bound}
\end{align}
for $1\leq h\leq b-a$, with $h<b-a$ for the gain, and 
uniformly in $a$, $b$, $T$ and $\gamma$.

For $q\in\left\{\mathrm c,\mathrm r\right\}$, the Kalman prediction-mean recursion is given as $\hat{\alpha}_{t+1\mid t}^q
=
A_{t+1}\hat{\alpha}_{t\mid t-1}^q
+
K_t^q
(
y_t-Z_t\hat{\alpha}_{t\mid t-1}^q
).$ Defining
$d_t=
\hat{\alpha}_{t\mid t-1}^{\mathrm c}
-
\hat{\alpha}_{t\mid t-1}^{\mathrm r}$
and subtracting the recursion for $q=\mathrm r$ from that for
$q=\mathrm c$ gives
\begin{align}
d_{t+1}
&=
L_t^{\mathrm c}d_t
+
\left(K_t^{\mathrm c}-K_t^{\mathrm r}\right)
\left(
y_t-Z_t\hat{\alpha}_{t\mid t-1}^{\mathrm r}
\right).
\intertext{
Bounded gains, uniform exponential stability, and bounded
initialization give
$\|d_{a+1}\|\leq
C(1+\sum_{r=0}^{a-1}\phi^r\|y_{a-r}\|)$.
The restarted prediction mean is likewise bounded by a
geometrically weighted sum of observations following the
restart. Iterating the difference recursion and using
Equation~\eqref{eq:restart_filter_bound}, with $\phi$
enlarged if necessary, therefore gives}
\left\|d_{a+h}\right\|
&\leq
C\phi^h
\left(
1+
\sum_{r=0}^{a-1}
\phi^r\left\|y_{a-r}\right\|
+
\sum_{r=1}^{h-1}
\left\|y_{a+r}\right\|
\right),
\label{eq:restart_mean_bound}
\end{align}
for $1\leq h\leq b-a.$
The first sum controls the state inherited by the continued filter
and the second the effect of the gain difference after the restart.

Up to a common constant, $$\ell_t^q=-\frac12\left(\log\det F_t^q
+\left(y_t-Z_t\hat{\alpha}_{t\mid t-1}^q\right)^\prime
\left(F_t^q\right)^{-1}
\left(y_t-Z_t\hat{\alpha}_{t\mid t-1}^q\right)\right)$$ for
$q\in\left\{\mathrm c,\mathrm r\right\}$. Uniform boundedness and
nonsingularity of $F_t^q$ make the inverse and the log
determinant uniformly Lipschitz, so
Equation~\eqref{eq:restart_filter_bound} controls the difference
between the two log determinants and the two inverses, while
Equation~\eqref{eq:restart_mean_bound} controls the difference
between the prediction means. Expanding the quadratic terms and applying the covariance
and mean bounds above, together with weighted
Cauchy--Schwarz, gives, after summing over $t$ and enlarging
$\phi<1$ if necessary,
\begin{align}
\sum_{t=a+1}^{b}\left|\ell_t^{\mathrm c}-\ell_t^{\mathrm r}\right|
&\leq C\left(1+\sum_{t=1}^{T}\phi^{\left|t-a\right|}\left\|y_t\right\|^2\right),
\label{eq:restart_effect_bound}
\intertext{uniformly in $\gamma$. Since the geometric weights are summable, }
&\leq C\left(1+\max_{1\leq t\leq T}\left\|y_t\right\|^2\right).
\label{eq:uniform_restart_effect}
\end{align}
This bound holds uniformly over all admissible restart dates
$a,b$.

Under Assumptions~\ref{A1_bai} and
\ref{ass:regime_mle:i}, $y_t$ is Gaussian with uniformly
bounded mean and covariance. The Gaussian tail bound in
Proposition~1.1 of \citet{HsuKakadeZhang2012}, allowing
for the bounded mean, therefore gives constants $c_1,c_2$
independent of $t$ and $T$ such that
\begin{align}
P\left(\left\|y_t\right\|^2>c_1+c_2x\right)
&\leq\exp\left(-x\right),
\qquad x>0.
\label{eq_for_carried}
\intertext{Taking $x=M\log T$ with $M>1$ and a union bound over $t$ gives}
P\left(\max_{t\leq T}\left\|y_t\right\|^2>c_1+c_2M\log T\right)&\leq T^{1-M}\to0,
\end{align}
so $\max_{1\leq t\leq T}\|y_t\|^2=O_p(\log T)$ and Equation~\eqref{eq:uniform_restart_effect} is
$O_p(\log T)$ uniformly over the restart comparisons. When regressors are present, Equation~\eqref{eq_for_carried} holds for $x_t$ with adjusted constants, since the regressors are uniformly sub-Gaussian by Assumption~\ref{ass:regime_mle:v}. It also holds for $y_t$, which is then a Gaussian term plus a linear function of current and past regressors with summable weights. The same conclusion therefore follows.

Since the bound is uniform in $\gamma$ and there are at most $4m$
restart effects with $m$ fixed,
\begin{align*}
\sup_{k\in\mathcal K_\rho}\sup_{\gamma\in\Gamma^{m+1}}
\left|\log\Lambda_T\left(k,\gamma\right)
-\log\Lambda_T^{\mathrm{seg}}\left(k,\gamma\right)\right|
&=O_p\left(\log T\right).
\end{align*}
Because
$\left|\sup_\gamma f\left(\gamma\right)-\sup_\gamma g\left(\gamma\right)\right|
\leq\sup_\gamma\left|f\left(\gamma\right)-g\left(\gamma\right)\right|$,
the same bound holds uniformly over
$k\in\mathcal K_\rho$ for
$\left|\log\Lambda_T\left(k\right)-\log\Lambda_T^{\mathrm{seg}}\left(k\right)\right|
=\left|\mathcal R_T\left(k\right)\right|$, which proves
Equation~\eqref{eq:split_remainder_global}.

At the true partition, restarts occur only at $k_1^0,\ldots,k_m^0$. The bound in Equation~\eqref{eq:restart_effect_bound} does not depend on $\gamma$ and has bounded expectation, since the weights are summable and $\sup_t\mathbb E\left[\left\|y_t\right\|^2+\left\|x_t\right\|^2\right]<\infty$. By Markov's inequality and the profiling inequality above, $\mathcal R_T\left(k^0\right)=O_p\left(1\right)$, which proves Equation~\eqref{eq:split_remainder_true}.  Since the proof does not use the trimming in $\mathcal K_\rho$, Equation~\eqref{eq:split_remainder_global} holds for all partitions with a fixed number of breakpoints.
\end{proof}
\begin{lemma}[Likelihood effect of moving one breakpoint]
\label{lem:carried_tail}
Suppose Assumptions~\ref{A1_bai}--\ref{ass:regime_mle} hold. Fix $i$. Let $k^{(r)}$ differ from $k^{(0)}$ only in its $i$th breakpoint, which is $k_i^0+r$ instead of $k_i^0$. All suprema below are restricted to integers $r$ for which both partitions are admissible. Here $\ell_t\left(k,\gamma\right)$ and $\ell_T\left(k,\gamma\right)=\sum_{t=1}^{T}\ell_t\left(k,\gamma\right)$ are as in Section~\ref{Model}, and $\ell_t\left(\gamma_j\right)$ is the contribution of the filter that uses $\gamma_j$ at every date. All filters start from the stationary initialization, under $\gamma_1$ for the carried filters and under $\gamma_j$ for the constant-parameter filters. Write $a=\min\left\{k_i^0,k_i^0+r\right\}$, $b=\max\left\{k_i^0,k_i^0+r\right\}$ and, for $\gamma\in\Gamma^{m+1}$,
\[
\xi_T^{(i)}\left(r;\gamma\right)=\sum_{t=b+1}^{T}\left\{\ell_t\left(k^{(r)},\gamma\right)-\ell_t\left(k^{(0)},\gamma\right)\right\}.
\]
\begin{enumerate}[label=(\roman*),ref=(\roman*)]
\item\label{lem:carried_tail:i}
If the state consists of current and lagged observations and observed regressors, without measurement error, then $\xi_T^{(i)}\left(r;\gamma\right)=0$.
\item\label{lem:carried_tail:ii}
Suppose $\nu_T\to0$ satisfies Equation~\eqref{eq:shrink}.
The likelihood difference after the reassigned block
satisfies, for every fixed $C,M>0$,
\begin{align}
\sup_{\substack{
 |r|\leq M\nu_T^{-2},\ \gamma\in\Gamma^{m+1}\\
 \|\gamma_{i+1}-\gamma_i\|\leq C\nu_T}}
|\xi_T^{(i)}(r;\gamma)|
&=O_p\!\left(\nu_T\log(2+\nu_T^{-2})\right)=o_p(1).
\label{eq:carried_state_tail_uniform}
\end{align}

\item\label{lem:carried_tail:iii}
For the same sequence $\nu_T$, the change in the log-likelihood from moving the breakpoint is approximately the sum of $\ell_t(\gamma_i)-\ell_t(\gamma_{i+1})$ over the reassigned dates, with the sign of $r$. The difference is zero when $r=0$. In particular, for every fixed $C,M>0$,
\begin{align}
\sup_{\substack{
 |r|\leq M\nu_T^{-2},\ \gamma\in\Gamma^{m+1}\\
 \max_j\|\gamma_j-\gamma_1\|\leq C\nu_T}} &
\Bigg|
 \ell_T(k^{(r)},\gamma)-\ell_T(k^{(0)},\gamma)
 -\operatorname{sgn}(r)
 \sum_{t=a+1}^{b}
 \{\ell_t(\gamma_i)-\ell_t(\gamma_{i+1})\}
\Bigg|\\ &
=O_p\!\left(\nu_T\log(2+\nu_T^{-2})\right)=o_p(1).
\label{eq:carried_state_full_uniform}
\end{align}
\end{enumerate}
All bounds are uniform over the common admissible breakpoints,
with their number fixed.
\end{lemma}

\begin{proof}
Fix $r$ and $\gamma$. The carried filters under $k^{(r)}$ and $k^{(0)}$ coincide up to $a$, use different parameters on $\left\{a+1,\ldots,b\right\}$, and use the same observations and parameters after $b$. Any difference after $b$ comes from the filtered state mean and covariance inherited at $b$.

For part~\ref{lem:carried_tail:i}, the state at $b$ consists of observed quantities, so both filters have filtered mean $\alpha_b$ and filtered covariance zero at $b$, whatever their parameters. The two carried filters therefore produce identical contributions at every $t>b$, and $\xi_T^{(i)}\left(r;\gamma\right)=0$.

For part~\ref{lem:carried_tail:ii}, suppose $r\ne0$,
since $r=0$ is immediate. Although both filters
use the same regime parameter vector $\gamma$, their
different breakpoints assign different parameters on
$\{a+1,\ldots,b\}$. At each date, interpolate linearly
between the two assigned parameters, using $u\in[0,1]$.
Their difference is at most $C\nu_T$.
The interpolated parameters lie in $\Theta$ and are
constant on at most $m+2$ intervals.
Since the first-regime parameter remains $\gamma_1$,
all interpolated filters have the same stationary
initialization.

Fix $\gamma$ and the two partitions. All quantities below depend on the interpolation parameter $u$. This dependence is suppressed, and a dot denotes differentiation with respect to $u$. The time index identifies the system matrices assigned at each date. As in \citet{durbin2012time}, define the innovation covariance $F_t$, the Kalman gain $K_t$ and the matrix $L_t$ by
\[
 F_t=Z_tP_{t\mid t-1}Z_t'+H_t,\qquad
 K_t=A_{t+1}P_{t\mid t-1}Z_t'F_t^{-1},
 \qquad L_t=A_{t+1}-K_tZ_t.
\]
Differentiating the covariance and mean recursions gives
\[
 \dot P_{t+1\mid t}
   =L_t\dot P_{t\mid t-1}L_t'+E_t,
 \qquad
 \dot{\hat\alpha}_{t+1\mid t}
   =L_t\dot{\hat\alpha}_{t\mid t-1}+e_t.
\]
Here $E_t$ collects the terms containing derivatives of the system matrices, and $e_t$ collects these terms and $\dot K_t(y_t-Z_t\hat\alpha_{t\mid t-1})$.
The parameter derivatives of the system matrices are uniformly
bounded on $\Theta$, so their derivatives with respect to $u$
are bounded by $c_0\nu_T$.
Since prediction covariances are bounded and innovation covariances are uniformly nonsingular, $\|E_t\|\leq c_0\nu_T$.
Starting from $\dot P_{1\mid0}=0$, uniform exponential
stability therefore yields
$\|\dot P_{t\mid t-1}\|+\|\dot K_t\|\leq c_0\nu_T$,
and consequently $ \|e_t\|\leq c_0\nu_T
 \bigl(1+\|y_t\|+\|\hat\alpha_{t\mid t-1}\|\bigr).$
Throughout, constants are uniform over $u\in[0,1]$, the parameters and the admissible breakpoints.

Since $\hat\alpha_{t+1\mid t}=L_t\hat\alpha_{t\mid t-1}+K_ty_t$, bounded gains and uniform exponential stability bound the prediction mean by a geometrically weighted sum of past observations. Iterating the mean derivative
recursion from zero and integrating both derivatives over
$u\in[0,1]$ gives
\[
 \|P_{b+1\mid b}^{r}-P_{b+1\mid b}^{0}\|
 \leq c_0\nu_T,\qquad
 \|\hat\alpha_{b+1\mid b}^{r}
       -\hat\alpha_{b+1\mid b}^{0}\|
 \leq c_0\nu_T
 \left(1+\sum_{s=1}^{b}\phi^{b-s}\|y_s\|\right),
\]
where $\phi\in(0,1)$ is enlarged if necessary to absorb
geometric convolutions.

After $b$, the two filters use the same parameters and differ only in their prediction means and covariances at $b+1$, whose differences are bounded above. Expanding the likelihood contributions as in the proof of Lemma~\ref{lem:likelihood_ratio_splitting}, with these differences as starting values, and applying weighted Cauchy--Schwarz to bound the resulting cross and quadratic terms by squared observations, using $\nu_T\leq1$, gives
\begin{align}
 |\xi_T^{(i)}(r;\gamma)|
 &\leq c_0\nu_T
 \left(1+\sum_{t=1}^{T}\phi^{|t-b|}\|y_t\|^2\right).
 \label{eq:local_tail_bound}
\end{align}

It remains to bound the sum in Equation~\eqref{eq:local_tail_bound} uniformly over the admissible shifts, which affect it only through $b$. Fix $z\geq1$. Applying Equation~\eqref{eq_for_carried} with $x=z(1+|t-b|)$ at each date, and noting that each distance $|t-b|=h$ occurs for at most two dates, gives
\[
 P\Bigl(\|y_t\|^2>c_1+c_2z(1+|t-b|)\ \text{for some }t\Bigr)
 \leq2\sum_{h\geq0}e^{-z(1+h)}\leq c_0e^{-z}.
\]
If $\|y_t\|^2\leq c_1+c_2z(1+|t-b|)$ for all $t$, summability of $\phi^h(1+h)$ bounds the sum in Equation~\eqref{eq:local_tail_bound} by $c_0(1+z)$. There are at most $2M\nu_T^{-2}+1$ admissible shifts, so a union bound over them gives
\[
 P\Bigl(\max_{|r|\leq M\nu_T^{-2}}\sum_{t=1}^{T}\phi^{|t-b|}\|y_t\|^2>c_0(1+z)\Bigr)
 \leq c_0\bigl(2M\nu_T^{-2}+1\bigr)e^{-z}.
\]
With $z=2\log(2+\nu_T^{-2})$, the right side is at most $c_0(2M+1)(2+\nu_T^{-2})^{-1}\to0$, and $1+z\leq c_0\log(2+\nu_T^{-2})$. This bound does not depend on the regime parameters or the common breakpoints. Equation~\eqref{eq:local_tail_bound} therefore gives Equation~\eqref{eq:carried_state_tail_uniform}, since $\nu_T\log(2+\nu_T^{-2})\to0$.

For part~\ref{lem:carried_tail:iii}, first suppose $r>0$.
Moving the breakpoint from $a$ to $b$ assigns
$\gamma_i$, instead of $\gamma_{i+1}$, to observations
$a+1,\ldots,b$. The likelihood contributions agree
through $a$, so
\[
 \ell_T(k^{(r)},\gamma)-\ell_T(k^{(0)},\gamma)
 =
 \sum_{t=a+1}^{b}
 \left(\ell_t(k^{(r)},\gamma)-\ell_t(k^{(0)},\gamma)\right)
 +\xi_T^{(i)}(r;\gamma).
\]
Equation~\eqref{eq:local_tail_bound} controls the last term.
It remains to compare the contributions on the
reassigned block with those from filters using $\gamma_i$ and
$\gamma_{i+1}$ throughout the sample.

To justify the constant-parameter score and Hessian
expansion used later, we show that the actual likelihood
contributions on the reassigned block can be replaced
by constant-parameter contributions with negligible error.
Compare $\ell_t(k^{(r)},\gamma)$ with
$\ell_t(\gamma_i)$, and $\ell_t(k^{(0)},\gamma)$ with
$\ell_t(\gamma_{i+1})$. Here, $\ell_t(\gamma_i)$ is the time $t$ contribution
computed by a filter using $\gamma_i$ from initialization
through date $t$, and similarly for $\gamma_{i+1}$. Within each pair, the parameters therefore
agree on $\{a+1,\ldots,b\}$, but earlier parameter
differences may produce different predictions at $a+1$. These differences are small, since
\[
 \|\gamma_j-\gamma_q\|
 \leq \|\gamma_j-\gamma_1\|+\|\gamma_q-\gamma_1\|
 \leq 2C\nu_T,
 \qquad j\leq i,\ q\in\{i,i+1\}.
\]
The stationary initial means and covariances likewise
differ by $O(\nu_T)$, since they are continuously differentiable functions of the parameter with bounded derivative on $\Theta$. For the covariance, this follows from the Lyapunov equation, because $A$ is stable on $\Theta$.

The perturbation argument in the proof of
part~\ref{lem:carried_tail:ii} also applies to the
$O(\nu_T)$ initial differences, whose effects decay
geometrically. At $a+1$, it bounds the covariance
difference by $c_0\nu_T$ and the mean difference by
$c_0\nu_T$ times a constant plus a geometrically
weighted sum of past observation norms.

Within the block, each pair uses identical parameters.
The forgetting and likelihood-expansion argument in
Lemma~\ref{lem:likelihood_ratio_splitting}, applied as
in Equation~\eqref{eq:local_tail_bound}, therefore gives
\begin{align}
 &\sum_{t=a+1}^{b}
 \Bigl(
 |\ell_t(k^{(r)},\gamma)-\ell_t(\gamma_i)|
 +|\ell_t(k^{(0)},\gamma)-\ell_t(\gamma_{i+1})|
 \Bigr)\leq c_0\nu_T
 \left(1+\sum_{t=1}^{T}\phi^{|t-a|}\|y_t\|^2\right).\quad
 \label{eq:local_block_bound}
\end{align}
The constants are uniform in the admissible parameters
and breakpoints, with $\phi\in(0,1)$ enlarged if necessary.

Combining this block bound with
Equation~\eqref{eq:local_tail_bound}, applied with $2C$
in place of $C$, yields
\begin{align}
 &\Bigg|
 \ell_T(k^{(r)},\gamma)-\ell_T(k^{(0)},\gamma)
 -\sum_{t=a+1}^{b}
   \left(\ell_t(\gamma_i)-\ell_t(\gamma_{i+1})\right)
 \Bigg|\leq c_0\nu_T
 \left[
 2+\sum_{t=1}^{T}
 \left(\phi^{|t-a|}+\phi^{|t-b|}\right)\|y_t\|^2
 \right].
 \label{eq:local_full_bound}
\end{align}
For $r<0$, interchange $\gamma_i$ and $\gamma_{i+1}$
in the comparisons, giving the same bound with the
contrast multiplied by $\operatorname{sgn}(r)$.
For $r=0$, the difference is zero.

As in part~\ref{lem:carried_tail:ii}, the sums centered at $a$ and at $b$ are $O_p(\log(2+\nu_T^{-2}))$ uniformly over the admissible shifts, and this bound does not depend on the regime parameters or the common breakpoints. Since these sums enter the bound above with the factor $c_0\nu_T$, Equation~\eqref{eq:carried_state_full_uniform} follows.

\end{proof}

\section{Proofs of Theorems \ref{thm:rates_fullbreak}, \ref{thm:ssm_local_shrink}, and \ref{thm:ssm_break_shrink}}
\label{App:B}

\subsection{Proof of Theorem \ref{thm:rates_fullbreak}}
\label{proof:thm:rates_fullbreak}

The proofs in this appendix use lemmas proved in the Supplement \citep{Larsen2026supp}. Lemmas~\ref{S-L:score_basic} to~\ref{S-L10_ssm} give Propositions~\ref{S-Prop_1_bai} and~\ref{S-Prop_2_bai}, which bound the distance between the estimated and true breakpoints. Lemma~\ref{S-L11_ssm} is used for Theorem~\ref{thm:asym_dist}, Lemma~\ref{S-lem:nobreak_fclt_ssm} for the tests in Section~\ref{sec:testing}, and Lemma~\ref{S-lem:plugin_consistency} for the confidence intervals in Section~\ref{CI_construct}.

\begin{proof}[Proof of Theorem \ref{thm:rates_fullbreak}]
Proposition~\ref{S-Prop_2_bai} of the Supplement implies that, for every
\(\epsilon>0\), there exists \(C>0\) such that, for all sufficiently
large \(T\) and each \(i=1,\ldots,m\), with \(\nu_T=1\) in the fixed-break case, $P\left(
\left|\hat{k}_i-k_i^0\right|>C\nu_T^{-2}
\right) <
\epsilon.$ Thus,
\(\hat{k}_i-k_i^0=O_p\left(\nu_T^{-2}\right)\). Since
\(\hat{\tau}_i=\hat{k}_i/T\) and
\(k_i^0=\left\lfloor T\tau_i^0\right\rfloor\),
\begin{align*}
T\nu_T^{2}\left(\hat{\tau}_i-\tau_i^0\right)
&=
\nu_T^{2}\left(\hat{k}_i-k_i^0\right)
+
\nu_T^{2}\left(k_i^0-T\tau_i^0\right).
\end{align*}
The rounding term satisfies
\(\left|k_i^0-T\tau_i^0\right|<1\) and \(\nu_T\leq1\). Hence, $T\nu_T^{2}\left(\hat{\tau}_i-\tau_i^0\right)=O_p\left(1\right)$.

For the regime parameters, the uniform score and Hessian argument
in the proof of Proposition~\ref{S-Prop_2_bai} of the Supplement establishes the
\(\sqrt{T}\) rate uniformly over candidate partitions satisfying
$\max_{1\leq i\leq m}
\left|k_i-k_i^0\right|
\leq
R_T=\left\lfloor\sqrt{T}\,\nu_T^{-1}\right\rfloor.$
Since \(m\) is fixed and
\(\hat{k}_i-k_i^0=O_p\left(\nu_T^{-2}\right)\) for every \(i\), and \(\nu_T^{-2}\leq R_T\) for all sufficiently large \(T\) because \(\nu_T^{-1}\leq\sqrt T\) under Equation~\eqref{eq:shrink}, the estimated
partition satisfies this bound with probability approaching one.
Therefore, using
\(\hat{\gamma}_j=\hat{\gamma}_j\left(\hat{k}\right)\), we obtain
$\sqrt{T}\left(
\hat{\gamma}_j-\gamma_j^0
\right)
=
O_p\left(1\right),$ for $j=1,\ldots,m+1.$
\end{proof}

\subsection{Proof of Theorem \ref{thm:ssm_local_shrink}}
\label{proof:thm:ssm_local_shrink}

\begin{proof}[Proof of Theorem \ref{thm:ssm_local_shrink}]
Fix $M<\infty$ and set
$r_T\left(z\right)=\left\lfloor z\nu_T^{-2}\right\rfloor$.
Under Equation~\eqref{eq:shrink}, $\nu_T^{-2}=o\left(T\right)$.
Together with the spacing condition in Assumption~\ref{A3_bai} and
the rate
$\hat k_j-k_j^0=O_p\left(\nu_T^{-2}\right)$ from
Theorem~\ref{thm:rates_fullbreak}, this ensures that the
shifted partitions in Equation~\eqref{eq:local_likelihood_process}
are admissible uniformly over $z\in\left[-M,M\right]$ with
probability approaching one.

Consider first $z\in\left(0,M\right]$. Moving the candidate
breakpoint to the right assigns the observations in
$\mathcal I^{R}_{i,T}\left(z\right)$ to regime $i$ instead of regime
$i+1$. 
Let $k_z$ and $k_0$ denote the partitions in the two terms of $\mathcal G_{T,i}(z)$. Then $\mathcal G_{T,i}(z)$ lies between $\ell_T(k_z,\gamma)-\ell_T(k_0,\gamma)$ evaluated at $\hat\gamma(k_0)$ and at $\hat\gamma(k_z)$. By Equation~\eqref{S-eq:Prop2_param_rate}, the maximizers lie within $O_p(T^{-1/2})$ of the true parameters, which by Assumption~\ref{A4_bai} lie within $C\nu_T$ of each other, so Lemma~\ref{lem:carried_tail}\ref{lem:carried_tail:iii} replaces both bounds by the constant-parameter contrast on $\mathcal I^{R}_{i,T}(z)$ at the respective maximizers, up to $o_p(1)$. Replacing the maximizers by $\gamma_i^0$ and $\gamma_{i+1}^0$ in these contrasts changes them by $O_p((\sqrt T\nu_T)^{-1}+(T\nu_T^2)^{-1})=o_p(1)$ uniformly over this range, by a Taylor expansion with the score bound in Assumption~\ref{ass:shrink_fclt_ssm:i} and the Hessian envelope in Lemma~\ref{S-L:score_basic:i}. Hence
\begin{align}
\mathcal G_{T,i}\left(z\right)
&=
\sum_{t\in\mathcal I^{R}_{i,T}\left(z\right)}
\left(
\ell_t\left(\gamma_i^0\right)
-
\ell_t\left(\gamma_{i+1}^0\right)
\right)
+
o_p\left(1\right)
\intertext{uniformly for $z\in\left(0,M\right]$.
Here $\ell_t\left(\gamma_{i+1}^0\right)$ and $\ell_t\left(\gamma_i^0\right)$ are the contributions of the filters using $\gamma_{i+1}^0$ and $\gamma_i^0$ at every date. Assumption~\ref{A4_bai} gives
$\gamma_i^0=\gamma_{i+1}^0-\nu_T\delta_i$. An integrated
second-order Taylor expansion around $\gamma_{i+1}^0$ yields}
\ell_t\left(\gamma_i^0\right)
-
\ell_t\left(\gamma_{i+1}^0\right)
&=
-\nu_T\delta_i^\prime
s_t\left(\gamma_{i+1}^0\right)
+
\nu_T^2\delta_i^\prime
\left(
\int_0^1
\left(1-u\right)
\mathcal H_t\left(
\gamma_{i+1}^0-u\nu_T\delta_i
\right)
\,du
\right)
\delta_i.
\intertext{The anchored uniform convergence in
Assumption~\ref{ass:regime_mle:iv} and continuity of $J$
justify replacing the Hessian by
$\mathcal H_t(\gamma_{i+1}^0)$ uniformly on
$[\epsilon,M]$. The Hessian envelope bounds the scaled
error on $[0,\epsilon]$ by $O_p(\epsilon)$.
Letting $\epsilon\downarrow0$ gives a uniform
$o_p(1)$ remainder. Consequently,}
\mathcal G_{T,i}\left(z\right)
&=
-\nu_T\delta_i^\prime
\sum_{t\in\mathcal I^{R}_{i,T}\left(z\right)}
s_t\left(\gamma_{i+1}^0\right)
+
\frac{1}{2}\nu_T^2\delta_i^\prime
\sum_{t\in\mathcal I^{R}_{i,T}\left(z\right)}
\mathcal H_t\left(\gamma_{i+1}^0\right)
\delta_i
+
o_p\left(1\right)
\end{align}
uniformly for $z\in\left(0,M\right]$. 
For every $\epsilon>0$,
Assumption~\ref{ass:shrink_fclt_ssm:ii} gives uniformly for $z\in\left[\epsilon,M\right]$ that $ \frac{1}{r_T\left(z\right)}
\sum_{t\in\mathcal I^{R}_{i,T}\left(z\right)}
\mathcal H_t\left(\gamma_{i+1}^0\right)
 \xrightarrow{p}
-J_{i+1} $. Since
$\nu_T^2r_T\left(z\right)\to z$ uniformly on
$\left(0,M\right]$, multiplying the preceding average by
$\nu_T^2r_T\left(z\right)$ gives the curvature limit on
$\left[\epsilon,M\right]$. On the interval
$\left[0,\epsilon\right]$, the uniform Hessian partial-sum bound
used in the proof of Lemma~\ref{S-L7_Bai} shows that the scaled
curvature term is $O_p\left(\epsilon\right)$. Letting
$\epsilon\downarrow0$ yields
\begin{align}
\nu_T^2
\sum_{t\in\mathcal I^{R}_{i,T}\left(z\right)}
\mathcal H_t\left(\gamma_{i+1}^0\right)
&\xrightarrow{p}
-zJ_{i+1}
\intertext{uniformly for $z\in\left(0,M\right]$. Furthermore, by Assumption~\ref{ass:shrink_fclt_ssm:i},}
\nu_T
\sum_{t\in\mathcal I^{R}_{i,T}\left(z\right)}
s_t\left(\gamma_{i+1}^0\right)
&\overset{d}{\rightarrow}
\Sigma_{i+1}^{1/2}\mathbf B_{i+1}\left(z\right)
\end{align}
as a process on $\left(0,M\right]$. Combining the score and curvature
limits gives
\begin{align}
\mathcal G_{T,i}\left(z\right)
&\overset{d}{\rightarrow}
-\delta_i^\prime
\Sigma_{i+1}^{1/2}\mathbf B_{i+1}\left(z\right)
-
\frac{1}{2}z\delta_i^\prime J_{i+1}\delta_i
\intertext{as a process on $\left(0,M\right]$. Since
$\mathbf B_i$ and $\mathbf B_{i+1}$ are independent and
$-\mathbf B_{i+1}$ is also a standard Brownian motion, the limiting process
satisfies}
&\overset{d}{=}
\delta_i^\prime
\Sigma_{i+1}^{1/2}\mathbf B_{i+1}\left(z\right)
-
\frac{1}{2}z\delta_i^\prime J_{i+1}\delta_i.
\end{align}

For $z\in\left[-M,0\right)$, set $v=-z$ and apply Lemma~\ref{lem:carried_tail} with $M+1$ in place of $M$ to allow for rounding. Since $\left|r_T\left(z\right)+\left\lfloor v\nu_T^{-2}\right\rfloor\right|\leq1$, the shift $r_T\left(z\right)$ and the window $\mathcal I^{L}_{i,T}\left(v\right)$ differ by at most one observation. By the score and Hessian bounds used above, its contribution is $o_p\left(1\right)$ uniformly over $z\in\left[-M,0\right)$ and is absorbed into the remainder. The same argument applies after replacing
$\mathcal I^{R}_{i,T}\left(z\right)$ by
$\mathcal I^{L}_{i,T}\left(v\right)$, expanding
$\ell_t\left(\gamma_{i+1}^0\right)$ around $\gamma_i^0$, and using
$\gamma_{i+1}^0=\gamma_i^0+\nu_T\delta_i$. Applying the left-side
score and curvature limits in
Assumption~\ref{ass:shrink_fclt_ssm} gives
\[
\mathcal G_{T,i}\left(z\right)
\overset{d}{\rightarrow}
\delta_i^\prime
\Sigma_i^{1/2}\mathbf B_i\left(-z\right)
+
\frac{1}{2}z\delta_i^\prime J_i\delta_i
\]
on $\left[-M,0\right)$. At $z=0$, $r_T\left(0\right)=0$, so
$\mathcal G_{T,i}\left(0\right)=\mathcal G^{(i)}\left(0\right)=0$.
The joint score convergence in
Assumption~\ref{ass:shrink_fclt_ssm:i}, the uniform curvature limits,
and the uniform $o_p\left(1\right)$ remainders therefore give
$\mathcal G_{T,i}
\overset{d}{\rightarrow}
\mathcal G^{(i)}.$
\end{proof}

\subsection{Proof of Theorem~\ref{thm:ssm_break_shrink}}
\label{proof:thm:ssm_break_shrink}

\begin{proof}[Proof of Theorem~\ref{thm:ssm_break_shrink}]
Set $\hat z_T
=
\nu_T^2\left(\hat k_i-k_i^0\right).$
The process $\mathcal G_{T,i}\left(z\right)$ depends on $z$ only
through $\left\lfloor z\nu_T^{-2}\right\rfloor$, so it is a step
function that is constant on each interval
$\left[l\nu_T^2,\left(l+1\right)\nu_T^2\right)$ and jumps only on
the grid $\left\{l\nu_T^2\colon l\in\mathbb Z\right\}$, whose mesh
is $\nu_T^2$. Since $\hat k$ maximizes the profile likelihood over
$\mathcal K_\rho$, $\hat z_T$ is the smallest maximizer of this
step function, achieved at the left endpoint of the maximizing
plateau.

Theorem~\ref{thm:rates_fullbreak} gives
$\hat z_T=O_p\left(1\right)$, and, for every fixed $M<\infty$,
Theorem~\ref{thm:ssm_local_shrink} gives $\mathcal G_{T,i}
\overset{d}{\rightarrow}
\mathcal G^{(i)}$
in $\mathbb D\left(\left[-M,M\right],\mathbb R\right)$. All grid points in $\left[-M,M\right]$
correspond to partitions in $\mathcal K_\rho$ with probability
approaching one, so on this event $\hat z_T$ maximizes
$\mathcal G_{T,i}$ over $\left[-M,M\right]$ whenever
$\left|\hat z_T\right|\leq M$.
Since $\mathcal G^{(i)}$ has continuous sample paths and a finite and almost surely
unique maximizer, as noted after Theorem~\ref{thm:ssm_break_shrink}, the argmax
continuous mapping theorem, together with
$\hat z_T=O_p\left(1\right)$, yields
\[
\hat z_T
\overset{d}{\rightarrow}
\argmax_{z\in\mathbb R}
\mathcal G^{(i)}\left(z\right),
\]
which proves the result.
\end{proof}

\bibliography{references.bib}

\end{document}